\documentclass[a4paper,11pt]{article}
\pdfoutput=1

\usepackage{jheppub}
\usepackage[english]{babel}
\usepackage[utf8]{inputenc}
\usepackage[sort&compress]{natbib}

\usepackage[dvipsnames]{xcolor}
\usepackage{graphicx}%
\usepackage{epsfig}
\usepackage{dcolumn}%
\usepackage{bm}%
\usepackage{amsmath}
\usepackage{physics}
\usepackage{slashed}
\usepackage{siunitx}
\usepackage{float}
\usepackage{afterpage}
\usepackage{cleveref} %
\usepackage{caption}
\usepackage{subcaption}
\usepackage{tikz}
\usepackage[compat=1.1.0]{tikz-feynman}

\usetikzlibrary{arrows}
\usetikzlibrary{decorations.text}
\usetikzlibrary{backgrounds}
\usetikzlibrary{shapes.misc}
\tikzset{cross/.style={cross out, draw=black, fill=none, minimum size=2*(#1-\pgflinewidth), inner sep=0pt, outer sep=0pt}, cross/.default={2pt}}

\newcommand\identity{1\kern-0.25em\text{l}}

\crefname{equation}{Eq.}{Eqs.}
\Crefname{equation}{Eq.}{Eqs.}
\crefname{section}{Sec.}{Secs.}
\crefname{subsection}{Sec.}{Secs.}
\crefname{chapter}{Chap.}{Chaps.}
\crefname{figure}{Fig.}{Figs.}

\crefalias{appsection}{appendix}
\crefalias{appsubsection}{appendix}

\usepackage[textsize=small,colorinlistoftodos]{todonotes}
\newcommand{\tb}{\ensuremath{\bar{\theta}}}

\newcommand{\MPl}{\ensuremath{M_\text{Pl}}} %
\newcommand*{\hc}{\text{h.c.}}

\newcommand{\bea}{\begin{eqnarray}}
\newcommand{\eea}{\end{eqnarray}}

\newcommand{\beq}{\begin{equation}}
\newcommand{\eeq}{\end{equation}}

\preprint{MITP-26-066}

\begin{document}

\title{The Pandora Axion Model: Reducing the Axion Mass with Nelson-Barr}

\author[a]{Alexey Kivel,}\emailAdd{alkivel@uni-mainz.de}
\author[a]{Julien Laux,}\emailAdd{julaux@students.uni-mainz.de}
\author[a]{Felix Yu}\emailAdd{yu001@uni-mainz.de}

\affiliation[a]{\sl PRISMA$^{++}$ Cluster of Excellence \& Mainz Institute for Theoretical Physics\\
Johannes Gutenberg University, 55099 Mainz, Germany}

\abstract{We integrate the Anarchic Axion into Nelson-Barr models to provide a solution to the strong CP problem, which we dub the Pandora axion model. Inherent, problematic radiative corrections in Nelson-Barr constructions can be relaxed by the Pandora axion to satisfy the neutron electric dipole moment constraint. We study the range of parameters in the framework introduced in Ref.~\cite{Elahi:2023vhu} and identify the scalar, flavor, and ultraviolet  alignments that control the quality of the axion solution. A complementary pattern emerges: axion relaxation renders otherwise-excluded Nelson--Barr models viable near the canonical QCD-axion mass relation, while independent resolutions of the Nelson--Barr quality problem open the parametrically lighter axion regime. Phenomenologically, the axion lies outside of the canonical QCD-axion band in $(m_a, g_{a\gamma\gamma})$ parameter space, encompassing both ultra-light and heavy axions. In addition to motivating new axion searches, we establish a direct relationship to balance relaxation and radiative effects for classes of strong CP solutions.
}

\maketitle

\newpage
\section{Introduction}
\label{sec:intro}
The null results for the electric dipole moment of the neutron (nEDM) thus far~\cite{Abel:2020pzs} indicate that the strong force in the Standard Model (SM) is invariant under Charge-Parity (CP) symmetry.  This is puzzling because the corresponding Lagrangian of Quantum Chromodynamics (QCD) permits a CP-violating term, $\tb G \tilde{G}$, where $G$ denotes the gluon field strength tensor, $\tilde{G}$ its dual, and $\tb$ is the strong CP-violating parameter.  In the standard lore~\cite{ParticleDataGroup:2024cfk,tHooft:1976rip,tHooft:1976snw,Kim:2008hd,Yu:2023gdq}, such an operator would generate an nEDM (although this lore has been recently challenged, see Refs.~\cite{Ai:2020ptm, Ai:2022htq, Ai:2024vfa, Ai:2024cnp}), but given the experimental constraint of $|d_n| < 1.8 \times 10^{-26} e$cm at 90\% C.L.~\cite{Abel:2020pzs}, we have a corresponding constraint on $\tb \lesssim 7.5 \times 10^{-11}$~\cite{Pospelov:1999mv}.
The absence of an explanation for the fine tuning of $\tb$ is labeled the strong CP problem and remains an important driver for beyond the Standard Model (BSM) physics.  Currently, there are two viable classes of solutions to the strong CP problem, known as the Nelson-Barr solution~\cite{Nelson:1983zb, Barr:1984qx} and the Peccei-Quinn mechanism~\cite{Peccei:1977hh, Peccei:1977ur}, whereas the third class uses a massless SM up-quark to make the $\tb$ unphysical, but this is excluded by lattice measurements~\cite{Fodor:2016bgu}.

The Nelson-Barr (NB) solution~\cite{Nelson:1983zb, Barr:1984qx} postulates CP-conservation in the ultraviolet (UV) and thereby extends the Standard Model such that all CP-violation is induced spontaneously.  An implementation of this idea was proposed by Barr~\cite{Barr:1984qx} and an explicit model construction was developed by Bento, Branco, and Parada (BBP)~\cite{Bento:1991ez}, where the structure of the fermion content guarantees that tree-level CP violation resides in the weak sector~\cite{Bento:1990wv}, and $\tb$ is thereby only induced at loop order.  However, such models generally predict a too-large $\tb$, unless fine-tuning is introduced, as reviewed in Ref.~\cite{Dine:2015jga}. A recent study shows that NB models can predict ultralight dark matter~\cite{Dine:2024bxv}.

In contrast, the Peccei-Quinn (PQ) model~\cite{Peccei:1977hh, Weinberg:1977ma, Wilczek:1977pj} introduces an anomalous global $U(1)$ symmetry whose Goldstone boson, the QCD axion, relaxes $\tb$ as dictated by the QCD instanton-induced potential.  Canonical QCD axion models~\cite{Kim:1979if, Shifman:1979if, Dine:1981rt, Zhitnitsky:1980tq} construct an axion potential that leads to set relationships between the axion mass $m_a$, its decay constant $f_a$, and a limited range of axion-photon couplings $g_{a\gamma \gamma}$.  A common criticism of the canonical models is the necessary high accuracy of the PQ symmetry in order to keep the potential minimum CP-conserving, which constitutes the axion quality problem~\cite{Holdom:1982ex, Kamionkowski:1992mf, Kim:2008hd, Darme:2021cxx, Dine:2022mjw, Banerjee:2022wzk, Bonnefoy:2022vop}.  Many studies have proposed extensions of the canonical models to alleviate the axion quality problem, including~\cite{Choi:1985cb, Berezhiani:2000gh, Hook:2014cda, Fukuda:2015ana, Dimopoulos:2016lvn, Gaillard:2018xgk, Agrawal:2017ksf, Agrawal:2017evu, Hook:2018dlk, Hook:2019qoh, Gherghetta:2020ofz, Kivel:2022emq, Qiu:2023los, Asadi:2022vys}.

The motivation of this work is to combine the complementary approaches to the strong CP problem offered by the NB model and the PQ mechanism, aiming for a high quality axion solution to the strong CP problem with non-vanilla properties.  We will see that this combination helps to construct a viable UV-completion of the anarchic axion model~\cite{Elahi:2023vhu}, which demonstrated that a soft-breaking of the PQ symmetry can lead to unusually light axions that nonetheless solve the strong CP problem, albeit with fine-tuning.  Our UV completion hence serves to reduce the fine-tuning in the anarchic axion model and ensures the phenomenology shown in Ref.~\cite{Elahi:2023vhu} is robust.

We will observe that the assumed UV CP conservation aligns PQ-breaking operators with the NB vacuum, such that the only physical phase enters through the CP-breaking vev. Moreover, problematic radiative corrections to $\tb$ are relaxed dynamically by the axion, which we dub the Pandora axion (PAx), to comply with nEDM bounds. Assuming further that Planck-scale physics respects a discrete symmetry, the order of the discrete symmetry controls the quality of the axion solution. Our model presents a synergistic way to marry NB models with the PQ mechanism.

Phenomenologically the Pandora axion is pushed outside of the canonical QCD-axion band due to alignment of the axion potential induced by the extra structure from NB. Our model uses a finite $\mathbb{Z}_{2n}$ symmetry with $n\geq4$ to realize SCPV and the NB structure, and the Pandora axion spans a range of ultralight ($m_a\sim 10^{-6}\,\si{\eV}$) to heavy axions ($m_a\sim\si{GeV}$) for a given $f_a$. We show that such Pandora axions will be probed in the low mass regime by future haloscope experiments.

In \cref{sec:model} we construct the Pandora axion model, and this is followed in \cref{sec:CPviolation} by an extensive analysis of the CP violations in the weak and strong sector as well as the different sources of PQ symmetry breaking in the axion potential.
We present phenomenological implications in \cref{sec:pheno} in the $(m_a,g_{a\gamma\gamma})$ plane with the reach of experimental constraints from current and future experiments, and we conclude in \cref{sec:conclusions}. In \cref{sec:appendix}, we show our one-loop Nelson--Barr matching, the nEDM calculation, and the Goldstone basis construction used to identify the Pandora axion.

\section{The Pandora Axion Model}
\label{sec:model}
In this section we construct a Nelson--Barr model augmented with a Peccei-Quinn mechanism, which provides a UV completion of the anarchic axion from Ref.~\cite{Elahi:2023vhu}.
As shown in~\cite{Elahi:2023vhu}, adding soft PQ-symmetry breaking operators to the standard Dine-Fischler-Srednicki-Zhitnitsky (DFSZ) model~\cite{Dine:1981rt, Zhitnitsky:1980tq} can lighten standard DFSZ axions keeping the $g_{a\gamma \gamma}$ coupling fixed.

To construct the Pandora axion, we first add a second Higgs doublet scalar $H_2$ and a SM gauge singlet scalar $\Phi_1$ to the SM field content, mimicking the DFSZ model~\cite{Dine:1981rt, Zhitnitsky:1980tq}.  Second, we adopt the NB postulate~\cite{Nelson:1983zb, Barr:1984qx} that CP symmetry is manifest in the UV, and spontaneous CP violation (SCPV) is induced by the vev of a new scalar field $\Phi_2$~\cite{Bento:1990wv, Bento:1991ez}, which is a gauge singlet.  %
We also introduce a vector-like fermion $\chi$, which transforms as $(3, 1, 2/3)$ under SM gauge symmetry and communicates the SCPV to the SM quark sector.
In order to generate SCPV, we assign charges under a discrete $\mathbb{Z}_{2n}$ symmetry with $n\geq4$, generating a complex-valued vev for $\Phi_2$ and the corresponding PQ charges.  Third, we add a dark $SU(N)_D$ gauge symmetry with $N_\xi$ fundamental fermions $\xi^i$, which confine and give a dark QCD correction to the axion potential and lead to nonstandard axion masses without conflicting with nEDM constraints~\cite{Gherghetta:2016fhp,Dunsky:2023ucb}, related to small-size instanton constructions~\cite{Gaillard:2018xgk,Csaki:2019vte,Kivel:2022emq}.

These extensions address the shortfalls of the anarchic axion effective description~\cite{Elahi:2023vhu} in two important ways. The first detail concerns the prescribed cancellation between the soft-breaking of PQ symmetry in the anarchic axion model against the instanton-induced potential term.  Here, this cancellation is justified by the Nelson-Barr prescription, since the relative signs of these terms is either $\pm$ 1 at tree-level.  The second drawback of the anarchic axion model is the parametric fine-tuning of $\tb_{\rm eff}$ to satisfy the stringent nEDM constraints for non-vanilla phenomenology.  Now, this fine-tuning is softened because $\tb$ is only generated radiatively, and the axion relaxes $\tb$ to a residual $\tb_{\rm eff}$ that can be observed by future nEDM experiments.  This relaxation occurs because of the naturally small explicit PQ breaking generated by the dark $SU(N)_D$ gauge symmetry.

We show the field content of the model in \Cref{table:field_content1} along with the gauge representations under SM and the $SU(N)_D$ gauge symmetries, as well as the charges under a new global $\mathbb{Z}_{2n}$ symmetry with $n\geq4$.

\begin{table}[htb]
\centering
\begin{tabular}{| c||c|c|c|c||c|c|}
\hline
 Field & $SU(3)_c$ & $SU(2)_L$ & $U(1)_Y$ & $SU(N)_D$ & $\mathbb{Z}_{2n}$ & $U(1)_{PQ}$\\
 \hline
$Q_L^i$ & 3 & 2 & 1/6 & 1  & 0 & $X_Q$ \\
$u_R^i$ & 3 & 1 & 2/3 & 1  & 1 & $X_Q$-$X_1$ \\
$d_R^i$ & 3 & 1 & -1/3 & 1  & 0 & $X_Q$-$X_2$ \\
$L_L^i$ & 1 & 2 & -1/2 & 1  & 0 & $X_L$ \\
$e_R^i$ & 1 & 1 & -1 & 1  & 0 & $X_L$-$X_2$ \\ %
$H_1$ & 1 & 2 & -1/2 & 1  & $-1$ & $X_1$ \\
$H_2$ & 1 & 2 & 1/2 & 1  & 0 & $X_2$ \\
$\Phi_1$ & 1 & 1 & 0 & 1  & 1 & $X_3$ \\
\hline
$\chi_L$ & 3 & 1 & 2/3 & 1  & $n+1$ & $X_Q$-$X_1$ \\
$\chi_R$ & 3 & 1 & 2/3 & 1  & $n+1$ & $X_Q$-$X_1$ \\ %
$\Phi_2$ & 1 & 1 & 0 & 1  & $n$ & 0 \\
\hline
$\xi_L^j$ & 1 & 1 & 0 & $N$  & 1 & $X_\xi$ \\ %
$\xi_R^j$ & 1 & 1 & 0 & $N$  & 0 & $X_\xi$-$X_3$ \\
\hline
\end{tabular}
\caption[Field content and gauge charges of the Nelson--Barr axion model]{The field content of the Pandora axion model, with charges under SM gauge groups, the dark $SU(N)_D$ gauge group, and the global discrete symmetry group $\mathbb{Z}_{2n}$ with $n\geq4$, whose charges are defined modulo $2n$, and the global $U(1)_{PQ}$ symmetry. The first group of fields contains the field content of a traditional DFSZ axion, with $i=1,2,3$, the second group corresponds to the NB extension, and the third group comprises the dark $SU(N)_D$ fermion fields with $j=1,\ldots,N_\xi$.}
\label{table:field_content1}
\end{table}

The interaction Lagrangian comprises both the Yukawa terms and  the scalar potential.  The Yukawa interactions are
\begin{align}
\mathcal{L} \supset & - \bar{Q}_L \textbf{Y}_u H_1 u_R - \bar{Q}_L \textbf{Y}_d H_2 d_R + \text{h.c.} \ ,\\
\label{eq:AnAxYukawasNB}
 & - \bar{\chi}_L \left( \textbf{Y}_{\chi}^T \Phi_2 + (\textbf{Y}_{\chi}')^T \Phi_2^* \right) u_R - m_\chi \bar{\chi}_L \chi_R + \text{h.c.} \ , \\
\label{eq:DYukawasNB}
 & - \bar{\xi}_L \mathbf{Y}_\xi \Phi_1 \xi_R +\text{h.c.} \ ,
\end{align}
where $\textbf{Y}_{u,d}$ are the SM Yukawa matrices of dimension $3\times 3$, $\textbf{Y}_{\chi}$ and $\textbf{Y}_{\chi}'$ are the coupling vectors to the new vectorlike quark of dimension $3\times 1$, $\mathbf{Y}_\xi$ is the dark Yukawa matrix of dimension $N_\xi\times N_\xi$, with $N_\xi$ denoting the number of dark fermion flavors, and $m_\chi$ is a bare mass for $\chi$. Following the assumption of NB models that CP is conserved in the UV, all of these couplings are real.

The complex scalars have a potential which can be divided into a part that conserves the global symmetries and interactions that break the global symmetries,
\begin{align}
V  &= V_{\text{DFSZ, NB}} + V_{\text{PQ}} + V_{\text{SCPV}} \ , \\
V_{\text{DFSZ, NB}}
& = \sum_{i=1,2} \left( \mu_i^2 |H_i|^2 + \lambda_i |H_i|^4 \right) + \lambda |H_1|^2 |H_2|^2 + \lambda' |H_1 H_2|^2  \nonumber \\
& + \mu_3^2 |\Phi_1|^2 + \lambda_3 |\Phi_1|^4 + \lambda_{13} |H_1|^2 |\Phi_1|^2 + \lambda_{23} |H_2|^2 |\Phi_1|^2  \nonumber \\
& + \mu_4^2 |\Phi_2|^2 + \lambda_4 |\Phi_2|^4 + \lambda_{14} |H_1|^2 |\Phi_2|^2 + \lambda_{24} |H_2|^2 |\Phi_2|^2  + \lambda_{34}  |\Phi_1|^2 |\Phi_2|^2 \ ,
\label{eq:general_potential} \\[10pt]
V_{\text{PQ}} & =
  V_{\text{ break}}^{PQ}  - C_{\lambda} ( H_1 H_2 \Phi_1 +\text{h.c.} ) \label{eq:general_potential_breaking} \\[10pt]
V_{\text{SCPV}} & = 	  \label{eq:potentialSCPV}
\left(\Phi_2^2 + (\Phi_2^*)^2\right) \left( \mu_{34}^2 + \lambda_{341} |H_1|^2   + \lambda_{342} |H_2|^2  + \lambda_{343} |\Phi_1|^2   + \lambda_{344} |\Phi_2|^2 \right)
\nonumber \\
  & \quad + \lambda_{44} \left(\Phi_2^4 + (\Phi_2^*)^4\right)\ ,
\end{align}
where~\cref{eq:general_potential}
models the DFSZ axion construction augmented by a NB scalar,
~\cref{eq:general_potential_breaking} groups the PQ-defining and PQ-breaking terms, and~\cref{eq:potentialSCPV} generates SCPV.
The $C_\lambda$ term preserves the PQ symmetry and leads to a heavy pseudoscalar $A$. For any $n$, the Yukawa interactions and all terms in~\cref{eq:general_potential,eq:general_potential_breaking,eq:potentialSCPV} are invariant under the $\mathbb{Z}_{2n}$ charges of~\cref{table:field_content1}. The requirement $n\geq4$ ensures that every renormalizable scalar operator allowed by $\mathbb{Z}_{2n}$ also conserves the PQ symmetry. For $n=3$, the PQ-breaking operators $\Phi_1^3\Phi_2^{(\dagger)}$ would be allowed and give the axion a tree-level potential after SCPV. For $n\geq4$, explicit PQ breaking at the renormalizable level arises only through the QCD and $SU(N)_D$ anomalies, and the $V_{\text{ break}}^{PQ}$ term in~\cref{eq:general_potential_breaking} is generated nonperturbatively by $SU(N)_D$ confinement.

All couplings can be chosen real according to the NB postulate and the potential induces vacuum expecation values (vevs) $v_{1,2,3}$ and $v_\text{CP}\exp(i\alpha_\text{CP})\in\mathbb{C}$ for the scalars $H_{1}$, $H_{2}$, $\Phi_{1}$ and $\Phi_2$, respectively. Writing the Higgs doublets as $H_1=(H_1^0,H_1^-)^T$ and $H_2=(H_2^+,H_2^0)^T$, the electrically neutral fields have the non-linear representations:
\begin{align}
\nonumber H_1^0 &= \frac{v_1+h_1}{\sqrt{2}} e^{i a_1/v_1}\ , \qquad H_2^0 = \frac{v_2+h_2}{\sqrt{2}} e^{i a_2/v_2}\ ,\\
\Phi_1 &= \frac{v_3+h_3}{\sqrt{2}} e^{i a_3/v_3} \ , \qquad \Phi_2= \left( \frac{v_\text{CP}}{\sqrt{2}} e^{i\alpha_\text{CP}} + \frac{h_4}{\sqrt{2}} \right) e^{i a_4/v_\text{CP}} \ , \label{eq:NBdefAngModes}
\end{align}
where $h_i$ define the CP even radial modes, $a_i$ define the CP odd angular modes and $\alpha_\text{CP}$ is the CP-violating angle from SCPV. The axion Goldstone fields $a$ and $A$ and their decay constants are defined by a linear combination of the fields $a_1,a_2,a_3$ in an appropriate choice of basis described in~\Cref{sec:GoldstoneBasis} and shown in~\cref{eqn:mixingmatrix}.  This identifies the low-energy degrees of freedom and the spontaneous symmetry breaking pattern in our PAx model.

\section{CP violation analysis}
\label{sec:CPviolation}

We now analyze the CP-violation in the scalar potential, focusing on the induced SCPV in our model and how CP violation arises in both the weak and strong sectors.  In particular, strong CP violation originates from dark non-Abelian instantons, gets radiative corrections from SCPV, but is ultimately
relaxed by the axion present in the theory.

\subsection{Weak CP violation}
\label{subsubsec:weakCPviolation}
In NB models, CP is a good symmetry at high energies and CP violation emerges spontaneously at lower energies. It follows that all high-energy couplings can be chosen real until CP violation emerges in the form of a complex phase. In our model such a phase $\alpha_\text{CP}$ is induced in the vev of $\Phi_2$ according to the potential $V_{\text{SCPV}}$ in~\cref{eq:potentialSCPV}, which is based on the potential in the BBP model~\cite{Bento:1990wv}. Leaving out the Goldstone modes in~\cref{eq:NBdefAngModes}, the phase-dependent potential is
\begin{align}
    \label{eq:V_SCPVmininimization}
    V_\text{SCPV}
    &=
    v_\text{CP}^2\left[
    \frac{1}{2}\Lambda_\alpha^2\cos(2\alpha_\text{CP})
    +\frac{1}{4}\Lambda_v^2
    +\lambda_{44}v_\text{CP}^2\cos^2(2\alpha_\text{CP})
    +\frac{v_\text{CP}^2}{4}
    \left(\lambda_4-2\lambda_{44}\right)
    \right] \ ,
    \\[10pt]
    \tilde{\mu}_{34}^2
    &\equiv
    2 \mu_{34}^2
    + \lambda_{341} v_1^2
    + \lambda_{342} v_2^2
    + \lambda_{343} v_3^2 \ ,
    \\[6pt]
    \Lambda_\alpha^2
    &\equiv
    \tilde{\mu}_{34}^2
    + \lambda_{344} v_\text{CP}^2 \ ,
    \\[6pt]
    \Lambda_v^2
    &\equiv
    2 \mu_4^2
    + \lambda_{14} v_1^2
    + \lambda_{24} v_2^2
    + \lambda_{34} v_3^2 \ .
\end{align}
For the $\alpha_\text{CP}$-minimized potential to be locally stable
in the $v_\text{CP}$ direction, we take \begin{align}
\lambda_{44} > 0 \text{ and }
\lambda_4 >
2\lambda_{44}
+
\frac{\lambda_{344}^2}{4\lambda_{44}} \ .
\label{eq:lambda4_bound}
\end{align}
The SCPV branch further requires
\begin{align}
v_\text{CP}^2>0 \ ,
\qquad
\left|
\frac{\Lambda_\alpha^2}
{4\lambda_{44}v_\text{CP}^2}
\right|<1 \ .
\label{eq:SCPV_conditions}
\end{align}
The non-trivial minimum with
$\alpha_\text{CP} \neq 0, \pi$ and $v_\text{CP} \neq 0$
is given by
\begin{gather}
    \frac{\partial V}{\partial \alpha_\text{CP}} = 0
    \quad \Rightarrow \quad
    \cos(2\alpha_\text{CP})
    =
    -\frac{\Lambda_\alpha^2}
    {4\,\lambda_{44}\,v_\text{CP}^2} \ ,
    \label{eq:alphaCPmin_alpha}
    \\[8pt]
    \frac{\partial V}{\partial v_\text{CP}} = 0
    \quad \Rightarrow \quad
    v_\text{CP}^2
    =
    \frac{
    2\lambda_{44}\Lambda_v^2
    -
    \lambda_{344}\tilde{\mu}_{34}^2
    }{
    \lambda_{344}^2
    -
    4\lambda_4\lambda_{44}
    +
    8\lambda_{44}^2
    } \ ,
    \label{eq:alphaCPmin_v}
\end{gather}
where the $v_{\text{CP}}$ minimization condition~\cref{eq:alphaCPmin_v} follows from substituting~\cref{eq:alphaCPmin_alpha} into~\cref{eq:V_SCPVmininimization}, giving the effective potential
\begin{align}
    V\big|_{\alpha\text{-minimized}}
    =
    \frac{v_\text{CP}^2}{4}\Lambda_v^2
    +\frac{\lambda_4-2\lambda_{44}}{4}\,v_\text{CP}^4
    -\frac{\left(\Lambda_\alpha^2\right)^2}
    {16\,\lambda_{44}} \ .
\end{align}

To prove the nature of this stationary point, we evaluate the Hessian in the basis $\varphi$,
\begin{align}
    \label{eq:Phi2Hessian}
    \left[\partial^2 V\right]_{ij}
    \equiv
    \frac{\partial^2 V}
    {\partial \varphi_i\,\partial \varphi_j}
    \ , \qquad  \varphi_i =
    \left(\sqrt{2}\,\mathrm{Re}\Phi_2,\sqrt{2}\,\mathrm{Im}\Phi_2\right)_i
\end{align}
at the extremum $\langle \Phi_2 \rangle$, which is parametrized by
\[
\varphi_i = \left(v_\text{CP}\cos\alpha_\text{CP},v_\text{CP}\sin\alpha_\text{CP}\right)_i \ .
\]
The entries are
\begin{align}
    \label{eq:Phi2HessianEntries}
    \left[\partial^2 V\right]_{11}
    &=
    \frac{\Lambda_v^2}{2}
    +\tilde{\mu}_{34}^2
    +v_\text{CP}^2
    \left[
        \lambda_4\left(1+2\cos^2\alpha_\text{CP}\right)
        +6\lambda_{344}\cos^2\alpha_\text{CP}
        +6\lambda_{44}\cos(2\alpha_\text{CP})
    \right] \ ,
    \nonumber\\
    \left[\partial^2 V\right]_{22}
    &=
    \frac{\Lambda_v^2}{2}
    -\tilde{\mu}_{34}^2
    +v_\text{CP}^2
    \left[
        \lambda_4\left(1+2\sin^2\alpha_\text{CP}\right)
        -6\lambda_{344}\sin^2\alpha_\text{CP}
        -6\lambda_{44}\cos(2\alpha_\text{CP})
    \right] \ ,
    \nonumber\\
    \left[\partial^2 V\right]_{12}
    &=
    v_\text{CP}^2\sin(2\alpha_\text{CP})
    \left(\lambda_4-6\lambda_{44}\right) \ .
\end{align}
The two invariants relevant for checking that the stationary point is a local minimum in the $\Phi_2$ directions are
\begin{align}
    \label{eq:Phi2HessianInvariants}
    \Tr\left[\partial^2 V\right]
    &=
    \Lambda_v^2
    +4\lambda_4 v_\text{CP}^2
    +6\lambda_{344}v_\text{CP}^2\cos(2\alpha_\text{CP}) \ ,
    \nonumber\\
    \det\left[\partial^2 V\right]
    &=
    \left[\partial^2 V\right]_{11}
    \left[\partial^2 V\right]_{22}
    -
    \left(\left[\partial^2 V\right]_{12}\right)^2 \ .
\end{align}
On the SCPV branch, the angular curvature is
\begin{align}
    \left.
    \frac{\partial^2 V}{\partial\alpha_\text{CP}^2}
    \right|_{\rm ext}
    =
    8\lambda_{44}v_\text{CP}^4\sin^2(2\alpha_\text{CP})>0 \ ,
\end{align}
where the positivity follows from $\lambda_{44}>0$ and the non-trivial branch condition in~\cref{eq:alphaCPmin_alpha}.  Using the extremum conditions in~\cref{eq:alphaCPmin_alpha,eq:alphaCPmin_v}, the Hessian determinant reduces to
\begin{align}
    \label{eq:Phi2HessianDetBranch}
    \det\left[\partial^2 V\right]_{\rm ext}
    =
    16\lambda_{44}v_\text{CP}^4\sin^2(2\alpha_\text{CP})
    \left(
        \lambda_4
        -2\lambda_{44}
        -\frac{\lambda_{344}^2}{4\lambda_{44}}
    \right) \ .
\end{align}
Thus $\det[\partial^2 V]_{\rm ext}>0$ is precisely aligned with the radial-stability requirement in~\cref{eq:lambda4_bound}, together with $v_\text{CP}^2>0$ and the non-trivial SCPV branch.

After $\Phi_2$ acquires its complex vev, the Yukawa vectors $\textbf{Y}_{\chi}$ and $\textbf{Y}_{\chi}'$ in~\cref{eq:AnAxYukawasNB} communicate CP violation to the SM and $\chi$ fermions via the new $4\times 4$ up-quark mass matrix
\begin{align}
\mathcal{M}_u = \mqty(m_\chi & \textbf{B}^T \\ 0& \textbf{M}_u ) \ , \quad \textbf{M}_u \equiv \frac{\textbf{Y}_u}{\sqrt{2}} v_1\in\mathbb{R}^{3\times 3} \ ,
\end{align}
where $\textbf{B} = v_{\text{CP}}/\sqrt{2}\left( e^{i\alpha_\text{CP}} \textbf{Y}_{\chi} + e^{-i\alpha_\text{CP}} \textbf{Y}_{\chi}'\right)$.
The mass mixing effects of the new quark are determined by diagonalizing $\mathcal{M}_u$ to
\begin{align}
    \mathcal{M}_u' \equiv U_L^\dag \mathcal{M}_u U_R = \mqty( M_\chi & 0 \\ 0& \textbf{M}'_u  )\ ,
\end{align}
where $\textbf{M}'_u = \text{diag}(m_u, m_c, m_t)$ and $U_{L/R}$ are unitary matrices. The physical vector-like-quark threshold is
\begin{align}
    \label{eq:PAx_Mchi}
    M_\chi^2
    &\simeq m_\chi^2+\mathbf B^\dagger\mathbf B
    =m_\chi^2+\frac{v_\text{CP}^2}{2}y_B^2\ ,
    \\
    y_B^2
    &\equiv
    |\mathbf Y_\chi|^2+|\mathbf Y_\chi'|^2
    +2\cos(2\alpha_\text{CP})\,\mathbf Y_\chi^T\mathbf Y_\chi'\ ,
\end{align}
up to electroweak corrections.  We define $y_\chi\equiv\max(|\mathbf Y_\chi|,|\mathbf Y_\chi'|)$ as a measure of the overall strength of the Yukawa interactions coupling the CP-breaking scalar $\Phi_2$ to $\chi_L$ and the SM up-type quarks.  The effective combination $y_B$ sets the induced mass mixing, $|\mathbf B|=v_\text{CP}y_B/\sqrt{2}$, and satisfies $y_B=\mathcal O(y_\chi)$ unless the two terms in $\mathbf B$ cancel.  In the non-decoupling regime $m_\chi^2\lesssim\mathbf B^\dagger\mathbf B$ needed below for an unsuppressed CKM phase, a fixed physical threshold therefore requires parametrically
\begin{align}
    \label{eq:PAx_Ychi_hierarchy}
    y_\chi
    \sim \frac{M_\chi}{v_\text{CP}}
    =1.5\times10^{-5}
    \left(\frac{M_\chi}{1.5~\si{\tera\eV}}\right)
    \left(\frac{10^8~\si{\giga\eV}}{v_\text{CP}}\right)\ ,
\end{align}
up to order-one angular factors, according to~\cref{eq:PAx_Mchi}. Thus order-one $\mathbf Y_\chi^{\prime}$ generically give $M_\chi=\mathcal O(v_\text{CP})$, whereas $M_\chi\ll v_\text{CP}$ defines a small-Yukawa regime.

For the diagonalization of $\textbf{M}'_u$, it is convenient to write $U_{L}$ in the block form
\begin{align}
    \quad U_L = \mqty(T & R\\ S & U_u) \ ,
\end{align}
where $T\in\mathbb{C}$, $R\in\mathbb{C}^{1\times 3}$, $S\in\mathbb{C}^{3\times 1}$ and $U_u\in\mathbb{C}^{3\times3}$ diagonalizes the up-quark masses and enters the CKM matrix. Using the fact that $U_L^\dag \mathcal{M}_u \mathcal{M}_u^\dag U_L = (\mathcal{M}_u')^2 $ one derives the explicit expressions for $T$, $R$, $S$ and $U_u$, see Ref.~\cite{Bento:1991ez}. The relation for the up-quark mass matrix results in
\begin{align}
\label{eq:NB_squared_mass}
    (\textbf{M}'_u)^2 = U_u^\dag \left( \textbf{M}_u \textbf{M}_u^T - \frac{\textbf{M}_u \textbf{B} \textbf{B}^\dagger \textbf{M}_u^T }{M_\chi^2}+\order{v^4/M_\chi^2} \right) U_u \ ,
\end{align}
Since the first term inside the parentheses in~\cref{eq:NB_squared_mass} is real, a viable CKM phase at this order of $v^2 / M_{\chi}^2$  requires a complex second term.  An unsuppressed phase imposes two conditions associated with the denominator and the numerator.  The denominator, from~\cref{eq:PAx_Mchi}, must not be dominated by $m_\chi^2$, since otherwise the correction decouples as $\mathbf B^\dagger\mathbf B/m_\chi^2$. The numerator is complex only if no overall rephasing of \(\mathbf B\)
makes all its components real.
We hence require
\begin{align*}
    m_\chi^2 \lesssim \mathbf B^\dagger\mathbf B \ , \quad \text{ and } \quad \frac{|\mathbf B\times\mathbf B^*|}{\mathbf B^\dagger\mathbf B}
    =\mathcal O(1) \ .
\end{align*}
Throughout this work we assume both conditions and thereby reproduce an $\mathcal O(1)$ CKM phase~\cite{Perez:2020dbw}. Having established how spontaneous CP violation is transmitted to the weak sector, we now turn to the QCD and dark-\(SU(N)\) instanton effects that generate the axion potential and govern the strong-CP dynamics.

\subsection{Symmetry breaking from (dark) $SU(N)$ instantons}
\label{subsec:instantonsPQbreak}

In the following we derive contributions to the axion potential from instanton effects of QCD and the additional dark QCD $SU(N)_D$. Due to PQ-charged fermions, instanton fields of the corresponding confining non-Abelian gauge theory induce PQ-breaking terms in the axion potential below each confinement scale.

The first contribution is induced by the SM quarks, with the anomaly
\begin{align}
\label{eq:LQCD}
    \mathcal{L}_{G\tilde{G}} \supset &
    \frac{g_s^2}{32\pi^2} \left( \tb -  \left( \frac{a}{f_a} + \delta^2 \frac{A}{f_A} \right) \right)  G_{\mu\nu}^a \tilde{G}^{a\mu\nu} \ ,
\end{align}
where $\tb$ denotes the physical strong CP angle entering the QCD anomaly, $\tb=\theta_{\rm QCD}-\arg\det\mathcal M_q$. The decay constants and the ratio $\delta=f_A/f_a$ are defined in~\cref{sec:GoldstoneBasis}, and the anomaly argument follows from~\cref{eqn:angularCombinations}. In the CP basis used below, $\theta_{\rm QCD}=0$, the down-sector determinant is real, and the triangular up-sector mass matrix gives $\arg\det\mathcal M_u=\arg(m_\chi\det\mathbf M_u)=0\mod\pi$ before radiative corrections. Below $\Lambda_\text{QCD}$ the axion potential receives a PQ-breaking contribution due to instantons, which is discussed in detail in Ref.~\cite{Kivel:2022emq}. Here, we neglect axion-meson mixings and simply take
\begin{align}
\label{eq:NBaxionQCDcontribution}
\mathcal{L}_{G\tilde{G}} \supset & \  \Lambda_\text{QCD}^4
    \cos\left( \tb - \left( \frac{a}{f_a} + \delta^2 \frac{A}{f_A} \right) \right) \ ,
\end{align}
where $\Lambda_\text{QCD}^4\equiv \frac{m_u m_d}{(m_u+m_d)^2} m_\pi^2f_\pi^2$.

Similarly, for the dark QCD we have the PQ-charged exotic fermions $\xi^i, i=1,\dots,N_\xi$ that transform fundamentally under $SU(N)_D$.  Due to the Yukawa coupling with $\Phi_1$ in~\cref{eq:DYukawasNB} the fermions $\xi^i$ necessarily have PQ charge and attain the mass $m_{i} = y_{i} v_3/\sqrt{2} \approx y_i v_a/\sqrt{2}$. Thus, an anomaly is induced for the $SU(N)_D$ gauge bosons of the form
\begin{align}
    \label{eq:LDarkAnomaly}
    \mathcal{L}_D \supset &
    \frac{g_D^2}{32\pi^2} \frac{N_\xi}{N_g} \left( \frac{a}{f_a} - \frac{A}{f_A} \right)  G_{D, \mu\nu}^a \tilde{G}_D^{a, \mu\nu} \ ,
\end{align}
where $G_{D, \mu\nu}^a$ represents the field strength tensor of the dark gauge bosons, $g_D$ the corresponding gauge coupling and $N_g=3$ is the normalization from~\cref{eq:LQCD}. Since $\Phi_2$ does not couple to the $\xi^i$, there is no dark strong CP violation.

The next step is to obtain the contribution to the axion potential by integrating out the dark gauge bosons, which is done for QCD in Ref.~\cite{Kivel:2022emq}. Following the same procedure we calculate the dynamical change in the expectation value $\langle G\tilde{G}\rangle$
where the axion dependence is included explicitly as a phase in the determinantal operator
\begin{align}
\mathcal{L}_{D,\text{det}} =
(-1)^{N_\xi} K_D^{4 - 3 N_\xi}
\left( \prod\limits_{i=1}^{N_\xi}
\det(\bar{\xi}_L^i \xi_R^i )
\right) \exp(-i \frac{N_\xi}{N_g}\left( \frac{a}{f_a} - \frac{A}{f_A} \right)  ) + \text{h.c.} \ ,
\label{eq:LdetDarkSUNAnAx}
\end{align}
where $K_D$ is the dark instanton amplitude and $N_\xi$ is the number of exotic quarks with PQ charge.

\begin{figure}[tb]
\centering
\begin{subfigure}{0.48\textwidth}
\centering
\begin{tikzpicture}
\node[circle,draw, minimum size = 1.7cm,color = black, fill = gray!30] (center) at  (0,0) {$SU(N)_D$};
\begin{scope}[on background layer]
\node[circle,draw,inner sep =0pt, minimum size = 6pt,color = white] (helper) at  (0,0){};
\node[circle,draw,inner sep =0pt, minimum size = 6pt,color = black,fill=black, label = below:$\langle \bar{\xi}\xi\rangle$] (A) at (-2.16,-1.25){};
\draw[thick] (helper.-60) -- (A.-60);
\draw[thick] (helper.150) -- (A.150);
\end{scope}
\end{tikzpicture}
\caption{\label{subfig:NB_axion_instanton_bubble1}}
\end{subfigure}
\vspace{15pt}
\begin{subfigure}{0.48\textwidth}
\centering
\begin{tikzpicture}
\node[circle,draw, minimum size = 1.7cm,color = black, fill = gray!30] (center) at  (0,0) {$SU(N)_{D}$};
\begin{scope}[on background layer]
\node[circle,draw,inner sep =0pt, minimum size = 6pt,color = white] (helper) at  (0,0){};
\coordinate (A) at (-2.16,-1.25){};
\node[cross=3,rotate=22,label = below left:$m_\xi\Lambda_\xi^2$] at (A){};
\draw [thick] (helper) to [out=250,in=10] (A);
\draw [thick] (helper) to [out=170,in=60](A);
\end{scope}
\end{tikzpicture}
\caption{\label{subfig:NB_axion_instanton_bubble2}}
\end{subfigure}
\caption[Instanton diagrams for the Nelson--Barr axion model]{Instanton diagrams of the model, where $\xi$ denotes the light dark-quark flavor in the dark QCD extension, see~\cref{table:field_content1}. Diagram~(\ref{subfig:NB_axion_instanton_bubble1}) uses the quark condensate denoted by $\bullet$, while diagram~(\ref{subfig:NB_axion_instanton_bubble2}) uses one insertion of the quark mass, symbolized by~$\times$.
\label{fig:instaFlowersDark}}
\end{figure}
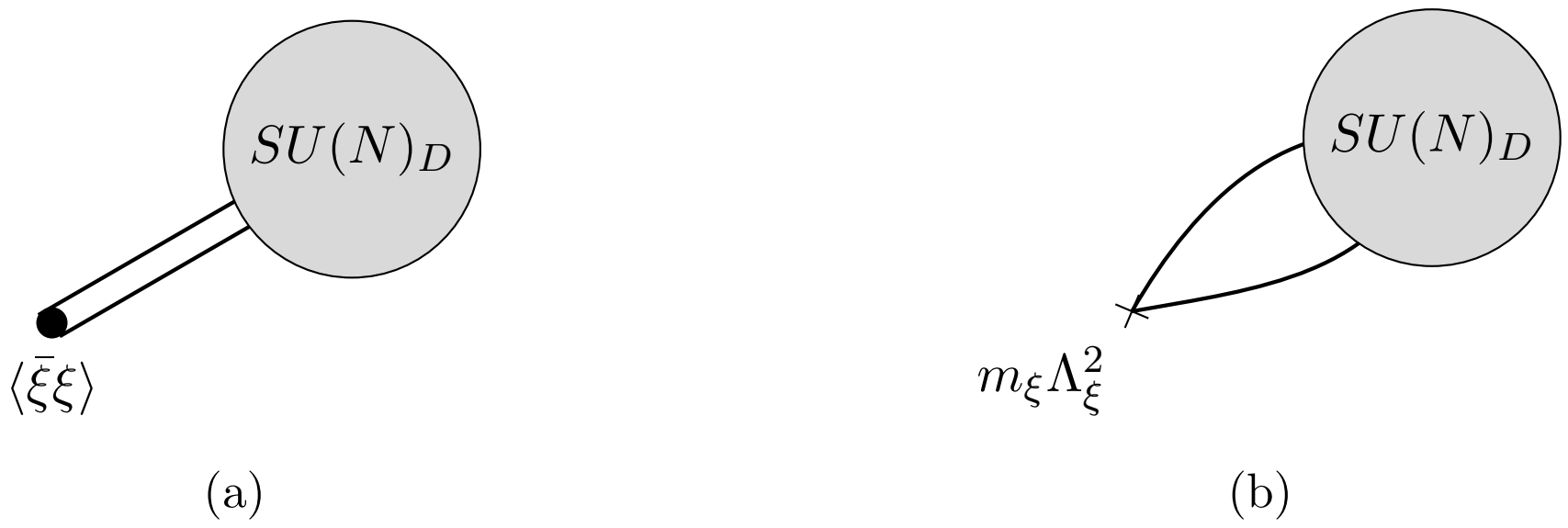

Since the determinantal operator is non-perturbative, effects from fermions heavier than the confinement scale are suppressed. We assume that a single dark-quark flavor, denoted by $\xi\equiv\xi^{i_*}$, is sufficiently light. There are then two leading contributions from~\cref{eq:LdetDarkSUNAnAx}, shown diagrammatically in~\cref{fig:instaFlowersDark}. They are calculated to be
\begin{align}
    \mathcal{L}_{D,\text{det}}& = \frac{v_D^3}{2} K_D \cos(\frac{N_\xi}{N_g} \left( \frac{a}{f_a} - \frac{A}{f_A} \right) ) + K_D m_\xi \Lambda_\xi^2 \cos (\frac{N_\xi}{N_g} \left( \frac{a}{f_a} - \frac{A}{f_A} \right) ) \\
    & \equiv  \frac{1}{2} \left( \Lambda_D^4 + m_\xi \Lambda_\text{inst}^3 \right)  \cos (\frac{N_\xi}{N_g} \left( \frac{a}{f_a} - \frac{A}{f_A} \right) )  \ ,
    \label{eq:NBaxionDarkContribution}
\end{align}
where $v_D^3 = \langle \bar{\xi}\xi\rangle$ is the dark quark condensate, $ \Lambda_D^4 = K_D v_D^3$ is the dark QCD scale and $\Lambda_\text{inst}^3 = 2 K_D \Lambda_\xi ^2$ is a simplified parameter. The important difference to the QCD contribution in~\cref{eq:NBaxionQCDcontribution} is the term with $m_\xi \sim y_\xi v_a \sim f_a$, which induces a splitting in the axion band.

Including the QCD instanton effects from~\cref{eq:NBaxionQCDcontribution} and integrating out the heavy $A$ field, the overall angular potential becomes
\begin{align}
- \frac{V_\text{ang}}{\Lambda_\text{QCD}^4}  &=  \cos(\frac{a}{f_a}) +  \frac{1}{2}\left( \frac{\Lambda_D^4}{\Lambda_\text{QCD}^4} + \frac{ y_\xi N_g f_a   \Lambda_\text{inst}^3  }{  \Lambda_\text{QCD}^4  } \right) \cos( \frac{N_\xi}{N_g} \left( \frac{a}{f_a} +  \tb \right) )  \nonumber \\
 &=  \cos(\frac{a}{f_a}) +  \frac{1}{2}\left( \frac{\Lambda_D^4}{\Lambda_\text{QCD}^4} + \frac{ f_a     }{  f_\text{max}^D  } \right) \cos( \frac{N_\xi}{N_g} \left( \frac{a}{f_a} +  \tb \right) )  \label{eq:angularPotentialDarkQCD} \ ,
\end{align}
where we shifted the $\tb$ dependence, analogously to the anarchic axion, solely into the dark QCD term and defined
\begin{align}
    f_\text{max}^D \equiv \frac{ \Lambda_\text{QCD}^4}{N_g y_\xi \Lambda_\text{inst}^3}\ .
\end{align}
Expanding the result in $a/f_a$ we derive the new parametric equation for the tadpole $\tb_{\rm eff}$ and the Pandora axion mass $m_a^2$ to be
\begin{align}
\label{eq:thetaEff}
& \sin(\tb_{\rm eff}) - \frac{1}{2} \left( \frac{N_\xi}{N_g} \right) \left( \frac{f_a}{f_\text{max}^D } +  \frac{\Lambda_D^4}{\Lambda_\text{QCD}^4}  \right) \sin \left(  \frac{N_\xi}{N_g}(\tb -\tb_{\rm eff}) \right) = 0 \ , \\
\label{eq:NBAxionMass}
& m_a^2  =
\frac{\Lambda_\text{QCD}^4}{f_a^2}\left(\cos\left(\tb_{\rm eff}\right)+  \frac{1}{2} \left( \frac{N_\xi}{N_g} \right)^2 \left( \frac{f_a}{f_\text{max}^D } +  \frac{\Lambda_D^4}{\Lambda_\text{QCD}^4} \right) \cos\left( \frac{N_\xi}{N_g}(\tb -\tb_{\rm eff})\right) \right) \ .
\end{align}
Combining~\cref{eq:NBAxionMass} and ~\cref{eq:thetaEff} gives an expression for $m_a^2$ which is independent of the dark QCD scale,
\begin{align}
\label{eq:NBAxionMass2}
m_a^2  =
\frac{\Lambda_\text{QCD}^4}{f_a^2} \left( \cos\left(\tb_{\rm eff}\right) + \frac{N_\xi}{N_g} \sin\left(\tb_{\rm eff}\right) \cot( \frac{N_\xi}{N_g}    \left(\tb - \tb_{\rm eff} \right) ) \right)\ .
\end{align}
Note that removing dark QCD by $\Lambda_\text{inst},\Lambda_D\rightarrow 0$ we have $f_a/f_\text{max}^D \rightarrow 0$ and $\sin \tb_{\rm eff}\rightarrow 0$, which recovers the canonical relation $m_a^2 f_a^2 = \Lambda_\text{QCD}^4$ with $\tb_{\rm eff}=0$. Thus the dark QCD instantons induce a deviation from the canonical QCD axion band in $(m_a, f_a)$ parameter space captured by $\tb_{\text{eff}}$ parameter. From the point of view of the anarchic axion, the dark QCD extension provides a naturally soft PQ-breaking for $\Lambda_D\lesssim \Lambda_\text{QCD}$ since
\begin{align}
\label{eq:NBffmaxRelationComparison}
\frac{f_a}{f_\text{max}} \sim \frac{f_a}{f_\text{max}^D}\sim\frac{ m_\xi  \Lambda_\text{inst}^3  }{  \Lambda_\text{QCD}^4 }\sim \frac{\Lambda_D^4}{ \Lambda_\text{QCD}^4}\lesssim 1 \ ,
\end{align}
where we assumed $\Lambda_D\sim v_D\sim\Lambda_\text{inst}$. The above relation motivates lighter than QCD axions in the case $\tb=\pi$, which is only achieved without dark QCD by fine-tuning PQ-breaking parameters.

\subsection{Assessing sources of Strong CP violation}
\label{subsubsec:strongCPviolation}

\subsubsection{The strong CP angle across thresholds}

Strong CP violation is absent in the UV because in NB models CP is assumed to be a good symmetry of nature.  We denote the strong CP parameter at scale $\mu$ by
\[
    \tb(\mu)=\theta_{\rm QCD}(\mu)-\arg\det\mathcal M_u(\mu) \ ,
\]
following the convention of Ref.~\cite{Alves:2025owr}.  We can construct $\tb(\mu = \Lambda_{\text{QCD}})$ by sequentially adding radiative and threshold contributions from each scale.

In the CP basis of the Nelson--Barr model, defined above the CP-breaking threshold $\Lambda_{\rm CP}\sim v_\text{CP}$, $\theta_{\rm QCD}=0$ and the SM Yukawa matrices and vector-like mass $m_{\chi}$ are real.  After $\Phi_2$ obtains a complex vev, CP violation is transmitted to the weak sector by the mixing vector $\mathbf B$, as discussed in~\cref{subsubsec:weakCPviolation}.  At tree-level, $\tb(\mu = \Lambda_{\text{CP}})$ remains on a CP-conserving branch because the full up-sector quark mass matrix is block triangular,
\begin{align}
\arg(\det(\mathcal{M}_u)) = \arg(m_\chi)+\arg(\det(\textbf{M}_u))  = 0\mod \pi \ ,
\label{eq:argdetMu}
\end{align}
where $m_\chi$ and $\textbf{M}_u$ are real.  However, radiative effects accumulated between $\Lambda_{\rm CP}$ and the vector-like-quark threshold $M_\chi$ from~\cref{eq:PAx_Mchi}, along with cutoff-suppressed Yukawa texture-breaking operators generated at the UV scale $\Lambda$, displaces the physical angle $\tb$ away from CP conservation.  We denote the resulting radiatively generated angle by
\begin{align}
    \Delta\tb \equiv
    \tb_{\text{rad}}(\mu \lesssim M_\chi)
    =\Delta\tb_{\rm loop}+\Delta\tb_{\rm UV} \label{eq:DeltaTB}\ ,
\end{align}
where $\Delta\tb_{\rm loop}$ is the leading-log loop contribution adapted from Ref.~\cite{Alves:2025owr}, and $\Delta\tb_{\rm UV}$ denotes the local cutoff-suppressed contribution.  When QCD instantons generate the axion potential at $\mu\simeq\Lambda_\text{QCD}$, the relevant initial angle is $\tb \text{ mod } \pi=\Delta\tb$ up to the choice of CP-conserving branch and small SM running effects not resolved here.
Based on the framework set out in Ref.~\cite{Perez:2020dbw},
we express these quantum corrections in terms of their impact on the up-quark
mass matrix $\mathcal{M}_u$
\begin{align}
    \Delta\tb & \cong - \Im\left[ \Tr(\mathcal{M}_u^{-1} \Delta\mathcal{M}_u) \right]  \ ,\\
    \Delta\mathcal{M}_u & %
    = \mqty(\Delta m_\chi & \Delta\textbf{B}^T \\ v \Delta\textbf{Y}_{Q\chi} & v\Delta\textbf{Y}_u) \ ,
\end{align}
where $\Delta X$ denotes the quantum correction to $X$, and
$\Delta\mathbf Y_{Q\chi}$ parametrizes an effective lower-left mass insertion
for $H_1\bar Q_L\chi_R$. Here \(\mathcal M_u\) and \(\Delta\mathcal M_u\) are evaluated in a common renormalization scheme just above the vector-like-quark threshold \(\mu>M_\chi\), with \(\Delta\mathcal M_u\) containing the corrections accumulated from \(\Lambda_{\rm CP}\) and the UV contributions evolved to this scale. This operator is absent from the renormalizable PAx
Lagrangian because of the $\mathbb Z_{2n}$ symmetry, and should therefore be
understood as loop- or higher-dimensional induced. Overall, $\Delta\tb$ arises from quantum corrections to the parameters $\mu, \textbf{Y}_u$ and $\textbf{Y}_{Q\chi}$, given by~\cite{Bento:1991ez,Dine:2015jga}
\begin{align}
    \label{eq:NBDeltatbRaw}
    \Delta\tb %
    = \Im\left( -\Tr(\textbf{Y}_u^{-1}\Delta\textbf{Y}_u) - \frac{1}{m_\chi} \left( \Delta m_\chi - \left( \textbf{B}^T \textbf{Y}_u^{-1} \right) \Delta \textbf{Y}_{Q\chi} \right) \right)  \ .
\end{align}
In contrast to standard BBP models, our model provides a dynamical relaxation by the axion at the QCD scale $\Lambda_\text{QCD}\sim 1\,\si{GeV}$. At this scale, the axion potential becomes active and relaxes $\tb(\Lambda_\text{QCD} <  \mu \leq M_\chi)=\Delta\tb$ to a smaller $\tb(\mu < \Lambda_\text{QCD})\equiv\tb_{\rm eff}$.
The axion mass and relaxation is controlled by the parameters from the PQ potential and the PQ breaking from dark QCD instantons.
We will prove that we always have non-vanilla parameter space for the axion where $\Delta\tb$ is relaxed to $\tb_{\rm eff}$ smaller than the nEDM constraint.
$\tb(\mu \simeq M_\chi)$ has its values close to $0$ or $\pi$ due to the NB texture discussed before, while $\Delta\tb$ defines how close.
The parameter space opens to lighter axions in the case that $\tb(\mu \simeq M_\chi)\approx \pi$ and $\Lambda_D < \Lambda_\text{dQCD}$, where $\Lambda_D$ is the dark QCD scale, which reduces the fine-tuning presented in the anarchic axion model~\cite{Elahi:2023vhu}.
Conversely, for $\tb(\mu \simeq M_\chi)\approx 0$ we get heavier axions.

The provided relaxation is directly dependent on the axion mass from~\cref{eq:NBAxionMass}, and can be derived from the tadpole equation,~\cref{eq:thetaEff}, where $\tb = \tb(\mu < M_\chi) = \{0,\pi\} + \Delta\tb $, depending on the chosen branch and following~\cref{eq:NBDeltatbRaw}.
The relaxation depends on $\Lambda_D$, and in the limit without dark QCD, {\it i.e.} $\Lambda_D\rightarrow 0$, we reproduce the DFSZ~axion that relaxes any $\tb(\mu \leq \Lambda_\text{QCD})$.
In the limit $\Lambda_D\rightarrow \infty$ the axion becomes ultra-heavy and no relaxation is provided, with $\Delta\tb=\tb(\mu\leq\Lambda_\text{QCD})$. In this regime quantum corrections from the NB model need to be suppressed to satisfy the nEDM constraint.

\subsubsection{One-loop scalar-threshold corrections}

\begin{figure}
    \centering
    \includegraphics[width=0.3\textwidth]{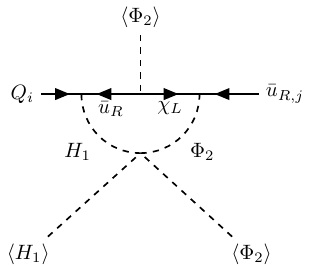}
\caption[One-loop threshold Feynman diagram for \tb~in the Pandora axion model]{One-loop Feynman diagram contributing to the scalar-threshold correction in the Pandora model up-type quark sector. It is the analogue of Fig.~1(a) of Ref.~\cite{Alves:2025owr}, with the dictionary given in~\cref{app:PAxOneLoopMatching}.\label{fig:NBtb1loopCorr}}
\end{figure}

We first isolate the loop-induced contribution $\Delta\tb_{\rm loop}$ to $\Delta\tb$.
We use the CP-basis leading-log invariant (see Eq.~(112) of Ref.~\cite{Alves:2025owr}), adapted to the up sector in~\cref{app:PAxOneLoopMatching}.
The diagram shown in~\cref{fig:NBtb1loopCorr} is the corresponding up-sector version of the scalar-threshold diagram in Fig.~1(a) of Ref.~\cite{Alves:2025owr}.
The leading-log result assumes separated scalar and vector-like-quark thresholds, $M_\chi\ll\Lambda_{\rm CP}\sim v_\text{CP}$, with all physical CP-breaking scalar masses taken to be of order $\Lambda_{\rm CP}$.  The result is
\begin{align}
    \label{eq:NBLoopcontribution}
    \Delta\tb_{\rm loop}
    &\equiv
    \frac{v_\text{CP}^2}{16\pi^2}
    \left(
        |\textbf{Y}_{\chi}'|^2
        -
        |\textbf{Y}_{\chi}|^2
    \right)
    \frac{1}{\det\left[\partial^2 V\right]}
    \log\left(\frac{\Lambda_{\rm CP}}{M_\chi}\right)
    \nonumber
    \\
    &\quad\times
    \Bigg[
    s_\alpha c_\alpha
    \left(
        \lambda_+ \left[\partial^2 V\right]_{22}
        -
        \lambda_- \left[\partial^2 V\right]_{11}
    \right)
    -
    \left(
        \lambda_- s_\alpha^2
        -
        \lambda_+ c_\alpha^2
    \right)
    \left[\partial^2 V\right]_{12}
    \Bigg] \ ,
\end{align}
where $M_\chi$ is the heavy vector-like-quark threshold, $\lambda_\pm=\lambda_{14}\pm2\lambda_{341}$, $s_\alpha=\sin\alpha_\text{CP}$, and $c_\alpha=\cos\alpha_\text{CP}$. The Hessian entries and $\det[\partial^2 V]$ are defined in~\cref{eq:Phi2Hessian,eq:Phi2HessianInvariants}.
In the fixed-$M_\chi$, non-decoupling regime considered here, the Nelson--Barr relation in~\cref{eq:PAx_Ychi_hierarchy} further gives $|\mathcal F_i|=\mathcal O(y_\chi)\sim M_\chi/v_\text{CP}$ for the corresponding real-scalar CP-basis Yukawas, up to angular factors and in the absence of cancellations in $\mathbf B$.  Consequently, although the logarithm in~\cref{eq:NBLoopcontribution} is enhanced by the $M_\chi \ll v_\text{CP}$ hierarchy, the full radiative correction scales parametrically as $(M_\chi/v_\text{CP})^2\log(v_\text{CP}/M_\chi)$.  The required small Yukawas are technically natural because their zero limit restores an approximate chiral symmetry~\cite{Alves:2025owr}.

This expression should be understood as the leading-log contribution in the effective truncation used here, rather than as a complete one-loop matching of the full two-Higgs-doublet, $\Phi_1$, and dark-sector EFT. Thus the loop correction is controlled by the scalar portal-propagator combination displayed in the lower line of~\cref{eq:NBLoopcontribution} and by the difference of the two Yukawa-vector norms. In typical NB models, this scalar combination is unsuppressed,
and the $\Delta \tb_{\text{loop}}$ is generally inconsistent with the nEDM measurement.

\subsubsection{UV contributions from higher-dimensional operators}

We move on to the second contribution $\Delta\tb_{\rm UV}$, which emerges from higher dimensional operators suppressed by a cut-off scale $\Lambda\leq\MPl$, where other new physics appears.
Assuming that the $\mathbb{Z}_{2n}$ symmetry is valid above the scale $\Lambda$, the leading operators, which are allowed for any $n$, contributing to $\Delta\tb$ are~\cite{Perez:2020dbw}
\begin{align}
\label{eq:NBDimOperators}
\mathcal{L}_{\text{dim.}>4}
&\supset
\sum_i^{N_g}
\frac{\bar{Q}_L^i H_1}{\Lambda}
\left[
    \left( \textbf{C}_u \right)_i \Phi_2
    +
    \left( \widetilde{\textbf{C}}_u \right)_i \Phi_2^\ast
\right]\chi_R
\nonumber\\
&\quad+
\frac{1}{\Lambda}
\left[
    C_{\chi}\Phi_2^2
    +
    \widetilde C_{\chi}(\Phi_2^\ast)^2
\right]
\bar{\chi}_L \chi_R
+ \hc + \cdots \ ,
\end{align}
where $\textbf{C}_u,\widetilde{\textbf{C}}_u\in\mathbb{R}^3$ and $C_{\chi},\widetilde C_{\chi}\in\mathbb{R}$ by the UV CP conserving assumption.
After SCPV, these operators induce
\begin{align}
    \Delta\textbf{Y}_{Q\chi}
    &=
    \frac{v_\text{CP}}{\sqrt{2}\Lambda}
    \left(
        e^{i\alpha_\text{CP}}\textbf{C}_u
        +
        e^{-i\alpha_\text{CP}}\widetilde{\textbf{C}}_u
    \right) \ ,
    \\
    \Delta m_\chi
    &=
    \frac{v_\text{CP}^2}{2\Lambda}
    \left(
        C_\chi e^{2i\alpha_\text{CP}}
        +
        \widetilde C_\chi e^{-2i\alpha_\text{CP}}
    \right) \ .
\end{align}
Defining the dimensionless coefficient
\begin{align}
    \label{eq:PAx_CUV}
    C_{\rm UV}
    \equiv
    \widetilde C_\chi-C_\chi
    + \mathbf Y_\chi^T\mathbf Y_u^{-1}\mathbf C_u
    - (\mathbf Y_\chi')^T\mathbf Y_u^{-1}\widetilde{\mathbf C}_u\ .
\end{align}
and using \cref{eq:NBDeltatbRaw}, the contribution to strong CP violation becomes
\begin{align}
\label{eq:NBSCPDimOperators}
\Delta\tb_{\rm UV}
&\equiv
\frac{v_\text{CP}^2}{2m_\chi\Lambda}
\sin(2\alpha_\text{CP})
\,C_{\rm UV}
\nonumber\\
&\simeq
\begin{cases}
\displaystyle
\frac{v_\text{CP}^2}{2M_\chi\Lambda}
\sin(2\alpha_\text{CP})\,C_{\rm UV} \ ,
& m_\chi\simeq M_\chi \ll v_\text{CP}\ ,\\[8pt]
\displaystyle
\frac{v_\text{CP}}{2\Lambda}
\sin(2\alpha_\text{CP})\,C_{\rm UV} \ ,
& m_\chi\simeq M_\chi\simeq v_\text{CP}\ .
\end{cases}
\end{align}
where the first line is general, while the bracket displays two regimes.
Here $m_\chi$ is the Lagrangian mass, whereas $M_\chi$ is the physical heavy-quark threshold and satisfies $M_\chi^2\simeq m_\chi^2+\mathbf B^\dagger\mathbf B$ by~\cref{eq:PAx_Mchi}. The denominator $m_\chi$ arises because $\Delta\tb_{\rm UV}$ measures the change in the phase of the mass determinant, whose tree-level value is $\det\mathcal M_u=m_\chi\det\mathbf M_u$ and is independent of $\mathbf B$.

As with $\Delta\tb_{\rm loop}$, the contribution $\Delta\tb_{\text{UV}}$ poses a quality problem for vanilla NB-models~\cite{Choi:1992xp, Dine:2015jga, Asadi:2022vys}.  To see this, note that $C_{\text{UV}}$ from~\cref{eq:PAx_CUV} must be highly suppressed, otherwise $\Delta \tb_{\text{UV}}$ can only become phenomenologically viable by a very large separation of scales.  We note that $C_{\text{UV}}$ is expected to $\mathcal{O}(1)$, because $(\mathbf Y_u^{-1})_{11}\sim10^5$ and multiplies a small $y_\chi \sim M_\chi/v_\text{CP}$ (see~\cref{eq:PAx_Ychi_hierarchy}), and the scale ratios generally cancel to be order 1.  Moreover, the contribution $\widetilde C_\chi-C_\chi$ is not Yukawa suppressed, and is also order 1.
We see that suppressing $C_{\rm UV}\ll1$ is motivated only from flavor alignment, small Wilson coefficients, or additional texture symmetries.

\subsubsection{The Nelson--Barr quality problem and Pandora axion relaxation}

The matched angle $\Delta\tb=\Delta\tb_{\rm loop}+\Delta\tb_{\rm UV}$ from~\cref{eq:NBLoopcontribution,eq:NBSCPDimOperators} is the initial condition for axion relaxation. We denote by $d_n^{\rm NB}$ the neutron EDM before axion relaxation and by $d_n^{\rm PAx}$ the result after relaxation. Both include the direct up-quark dipole~\cite{Alves:2025owr}, which the axion does not remove. We denote by $d_n^{\rm exp}$ the experimental upper limit on the magnitude of the neutron EDM, $1.8\times10^{-26}\,\mathrm{e\,cm}$ at 90\% confidence level from Ref.~\cite{Abel:2020pzs}, and impose
\begin{align}
\label{eq:NB_total_nEDM_main}
    d_n^{\rm NB}
    &\simeq
    -\left(0.0015\,\mathrm{e\,fm}\right)\Delta\tb
    -(0.20\pm0.02)\,d_u^\chi \ ,
    \\
\label{eq:PAx_total_nEDM_main}
    d_n^{\rm PAx}
    &\simeq
    -\left(0.0015\,\mathrm{e\,fm}\right)\tb_{\rm eff}
    -(0.20\pm0.02)\,d_u^\chi \ ,
    \\
\label{eq:PAx_nEDM_constraint}
    \lvert d_n^{\rm PAx}\rvert
    &\leq d_n^{\rm exp}=1.8\times10^{-26}\,\mathrm{e\,cm} \ .
\end{align}
Here $d_u^\chi$ is the direct up-quark EDM, with parametric scaling
\begin{align}
\label{eq:PAx_du_scaling_maintext}
    d_u^\chi
    \sim
    \frac{e}{16\pi^2}
    \frac{m_u}{M_S^2}
    y_\chi^2|w|^2
    \times\left(\text{order-one scalar and flavor factors}\right) \ ,
\end{align}
where its derivation, the hadronic coefficients, their uncertainties, and the restriction to the electromagnetic up-quark dipole, following Ref.~\cite{Alves:2025owr}, are discussed in~\cref{sec:nedm_direct_contribution}.

The scans use the conservative magnitude sum
\begin{align}
\label{eq:NB_nEDM_scan_estimate}
\lvert d_n^{\rm NB}\rvert_{\rm scan}
&\equiv
\left(1.5\times10^{-16}\,\mathrm{e\,cm}\right)\lvert\Delta\tb\rvert
+0.2~\lvert d_u^\chi\rvert \ ,
\end{align}
retaining the signed sum of loop and UV corrections inside $\Delta\tb$. The corresponding PAx estimate replaces $\lvert\Delta\tb\rvert$ with $\lvert\tb_{\rm eff}\rvert$. Because axion relaxation cannot remove the direct dipole, it leaves the theta budget
\begin{align}
\label{eq:PAx_theta_budget}
\lvert\tb_{\rm eff}\rvert_{\max}
&\equiv
\frac{d_n^{\rm exp}-0.2\lvert d_u^\chi\rvert}
{1.5\times10^{-16}\,\mathrm{e\,cm}} \ ,
\end{align}
which corresponds to the remaining $\tb_{\text{eff}}$ after Pandora axion relaxation.
We require this budget to be positive. Defining the normalized axion mass by
\begin{align}
\label{eq:PAx_Da_definition}
D_a\equiv\frac{m_a^2f_a^2}{\Lambda_\text{QCD}^4} \ ,
\qquad D_a^{\rm DFSZ}=1 \ ,
\qquad \frac{m_a}{m_a^{\rm DFSZ}}=\sqrt{D_a}
\quad\text{at fixed }f_a \ .
\end{align}
and taking $N_\xi=N_g$, we can combine~\cref{eq:thetaEff,eq:NBAxionMass2} to derive the exact signed identity
\begin{align}
\label{eq:PAx_Da_exact}
D_a
&=\cos\tb_{\rm eff}
+\sin\tb_{\rm eff}\cot(\Delta\tb-\tb_{\rm eff})
=\frac{\sin\Delta\tb}{\sin(\Delta\tb-\tb_{\rm eff})} \ .
\end{align}
The earlier shift by $\pi$ in~\cref{eq:argdetMu} cancels for the branch $\tb=\pi+\Delta\tb$. At vanishing numerator and denominator, the original potential equations apply, with $D_a=1$ in the canonical QCD limit.

\Cref{fig:NB_quality_axion_rescue} illustrates the Nelson--Barr quality problem and its resolution in our Pandora axion model. Although the NB texture fixes the tree-level strong CP angle to $0$ or $\pi$, radiative corrections and higher-dimensional UV operators regenerate $\Delta\tb$ and can violate the nEDM limit. The color map shows $\lvert d_n^{\rm NB}\rvert_{\rm scan}$ from~\cref{eq:NB_nEDM_scan_estimate}, including the direct dipole before axion relaxation, while the blue $D_a$ contours identify axion masses for which $d_n^{\rm PAx}$ satisfies the nEDM constraint at otherwise excluded points. Each panel varies $v_\text{CP}$ and one additional parameter about the benchmark
\begin{align}
&M_\chi=1.5~\si{\tera\eV} \ ,\qquad
\Lambda=2.4\times10^{18}~\si{\giga\eV} \ ,\qquad
\alpha_\text{CP}=\frac{\pi}{4} \ ,\qquad
(\lambda_+,\lambda_-)=(1,0.5) \ ,
\nonumber\\
&h\equiv\frac{\partial^2V}{v_\text{CP}^2}
=\begin{pmatrix}1&0.2\\0.2&1.5\end{pmatrix} \ ,\qquad
v_\text{CP}\in\left[1.5\times10^3,10^{10}\right]~\si{\giga\eV} \ .
\label{eq:PAx_moneyPlot_benchmark}
\end{align}
We use $C_{\rm UV}=10^{-5}$ unless scanned.  Numerical scan prescriptions and discussion of parametrics are given in~\cref{sec:PAx_nEDM_scans}.

The collider-scale vector-like quark (VLQ) mass follows the representative benchmark of Ref.~\cite{Alves:2025owr}. In the separated-threshold regime, the technically natural coupling $y_\chi\sim M_\chi/v_\text{CP}$ suppresses the leading-log loop as $(M_\chi/v_\text{CP})^2\log(v_\text{CP}/M_\chi)$, while the UV contribution grows as $C_{\rm UV}v_\text{CP}^2/(M_\chi\Lambda)$ for $m_\chi\simeq M_\chi$. Thus even this suppressed UV benchmark has a quality problem at both small and large $v_\text{CP}$. The choice $C_{\rm UV}=10^{-5}$ represents an assumed flavor alignment, texture, or small Wilson coefficients, rather than generic UV protection from the NB mechanism. We use it in the main figure because it displays both the unrelaxed boundary and axion-rescue contours clearly across the scans. The larger, loop-sized $C_{\rm UV}=10^{-3}$ and unsuppressed $C_{\rm UV}=1$ benchmarks are shown in~\cref{fig:NB_quality_axion_rescue_cuv_loop,fig:NB_quality_axion_rescue_cuv_unsuppressed} of~\cref{sec:PAx_nEDM_scans}. More points then require axion relaxation, which can still rescue those whose direct dipole stays below the nEDM limit, generally with $D_a$ much closer to unity.

The radiative loop depends on the Yukawa-norm difference $\Delta_Y\equiv|\mathbf Y'_\chi|^2-|\mathbf Y_\chi|^2$. The dash-dot curve in the bottom panel of~\cref{fig:NB_quality_axion_rescue} uses the illustrative baseline $\Delta_Y^{\rm bench}=(M_\chi/v_\text{CP})^2$ following the fixed-$M_\chi$ small-Yukawa regime, $y_\chi\sim M_\chi/v_\text{CP}$ by~\cref{eq:PAx_Ychi_hierarchy}. The panel varies $\Delta_Y$ directly in the loop term, retaining the baseline UV and direct-dipole prescriptions, showing the loop sensitivity to this subtraction, rather than a complete scan of Yukawa vectors. The phase scan holds the scalar quartics fixed and retunes the quadratic masses to maintain a stationary vacuum. The $h_{12}$ scan varies $\lambda_4$ at $\alpha_\text{CP}=\pi/4$ with the other quartics fixed. Both recalculate the Hessian and impose the scalar-potential conditions. The exact phases $0,\pi/2,\pi$ conserve weak CP and are excluded.

\afterpage{%
\begin{figure}[H]
    \centering
    \makebox[\textwidth][c]{\includegraphics[width=1.15\textwidth]{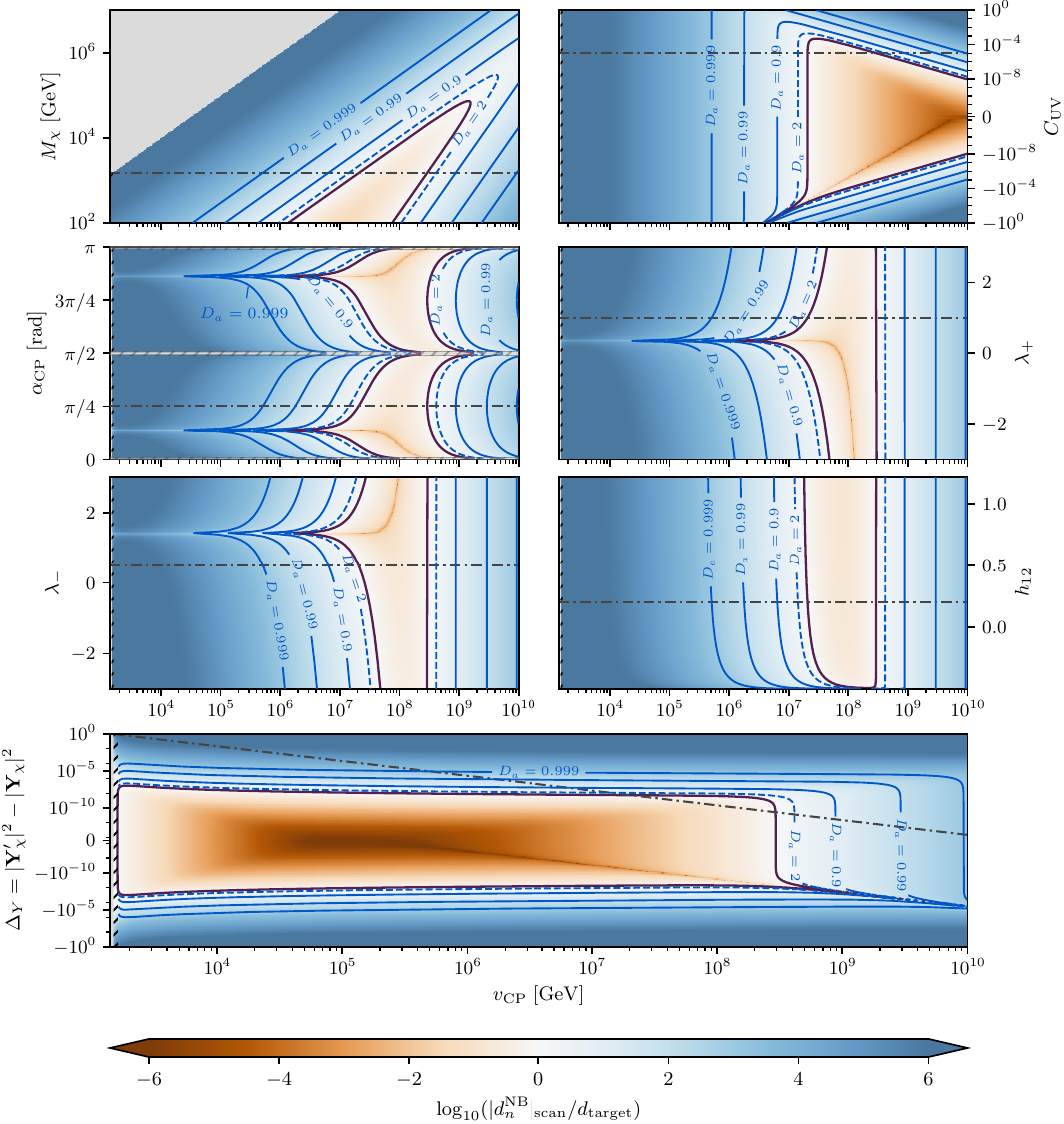}}
    \makebox[\textwidth][c]{%
    \begin{minipage}{1.1\textwidth}
    \caption[Nelson--Barr quality problem and axion rescue in parameter scans]{NB-only $\lvert d_n^{\rm NB}\rvert_{\rm scan}$ from~\cref{eq:NB_nEDM_scan_estimate} for the baseline in~\cref{eq:PAx_moneyPlot_benchmark}, with $C_{\rm UV}=10^{-5}$ unless varied. The colorbar divides by $d_{\rm target}=d_n^{\rm exp}$. Copper and blue lie below and above this bound, separated by the plum contour. Graphite dash-dot curves mark the baseline. Blue solid and dashed contours show the light- and heavy-branch $D_a$ boundaries in~\cref{eq:PAx_Da_nEDM_bound}, where relaxation makes $d_n^{\rm PAx}$ allowed. Masses toward $D_a=1$ are allowed. Gray lies outside $M_\chi<v_\text{CP}<\Lambda$. Hatching marks direct-dipole exclusions and exact CP-conserving phases, drawn with finite width for visibility.}
    \label{fig:NB_quality_axion_rescue}
    \end{minipage}}
\end{figure}
}

From~\cref{fig:NB_quality_axion_rescue} we see that the dominant phenomenological connection resulting from the parameter scan is the interplay between the theta budget and the allowed $D_a$ range.  To analyze this relationship, we give the analytic expressions for $D_a$ depending on the $\tb$ budget of the nEDM constraint.
Near the CP-conserving branches, $\tb_{\rm eff}$ and $\Delta\tb$ have opposite signs on the light axion mass branch and equal signs on the heavy axion mass branch. Saturating~\cref{eq:PAx_theta_budget} therefore gives
\begin{subequations}
\label{eq:PAx_Da_nEDM_bound}
\begin{align}
\label{eq:PAx_light_branch_tradeoff}
D_{a,\pi}^{\min}
&=\frac{\sin\lvert\Delta\tb\rvert}
{\sin\!\left(\lvert\Delta\tb\rvert+\lvert\tb_{\rm eff}\rvert_{\max}\right)}
\qquad (D_a<1) \ ,
\\
D_{a,0}^{\max}
&=\frac{\sin\lvert\Delta\tb\rvert}
{\sin\!\left(\lvert\Delta\tb\rvert-\lvert\tb_{\rm eff}\rvert_{\max}\right)}
\qquad (D_a>1) \ .
\end{align}
\end{subequations}
These expressions are valid in the domain $\lvert\Delta\tb\rvert+\lvert\tb_{\rm eff}\rvert_{\max}<\pi/2$, with the heavy-branch bound requiring $\lvert\Delta\tb\rvert>\lvert\tb_{\rm eff}\rvert_{\max}$. The Pandora axion rescues an otherwise excluded point for $D_{a,\pi}^{\min}\leq D_a\leq D_{a,0}^{\max}$, approaching complete theta relaxation at $D_a=1$. On the light branch,
\begin{align}
\label{eq:PAx_rescue_lightening_bound}
\lvert\Delta\tb\rvert>\lvert\tb_{\rm eff}\rvert_{\max}
\quad\Longrightarrow\quad
D_{a,\pi}^{\min}>\frac12 \ ,
\qquad m_a>\frac{m_a^{\rm DFSZ}}{\sqrt2} \ .
\end{align}
This is a lower mass bound\footnote{This also applies to all QCD axions. If axion relaxation is required, i.e. the phase misalignment \(\delta=|\pi-\tilde\theta|\) exceeds the allowed residual strong-CP angle (\(\delta>\tb_{\rm eff}^{\rm exp}\)), then the axion mass is bounded from below by \(m_a\gtrsim m_a^{\rm DFSZ}/\sqrt{2}\) at fixed \(f_a\).}  for parameter points that require axion rescue, at fixed $f_a$. Correspondingly, parametrically light axions remain possible when the unrelaxed contribution is already sufficiently suppressed by the Yukawa structure or UV coefficients.

These relations assume that QCD and dark QCD alone generate the axion potential. Cutoff-suppressed scalar operators can, however, also break the PQ symmetry directly, which we analyze next.

\subsection{Pandora Axion quality and  Planck-suppressed operators}
\label{subsec:pqsymm}

The global nature of the PQ symmetry permits explicit breaking from scalar operators suppressed by the cutoff, which we identify with $\MPl$ and assume to respect the $\mathbb{Z}_{2n}$ symmetry of~\cref{table:field_content1}. In a generic axion model with a PQ-charged singlet $\Phi$ and $\langle\abs{\Phi}\rangle=f_a/\sqrt{2}$, these operators can carry an arbitrary phase $\gamma$,
\begin{align}
-V_{\text{PQ-break}}&\supset \lambda \frac{\abs{\Phi}^{4} \left(  e^{i\gamma} \Phi + e^{-i\gamma} \Phi^\dag \right) }{\MPl}
=\frac{\lambda f_a^5}{2\sqrt{2}\, \MPl} \cos\left(\frac{a}{f_a} + \gamma \right) \nonumber \\
&\Rightarrow \  \abs{\delta\tb_{\rm eff}} \simeq \frac{\abs{\lambda \sin\gamma}\, f_a^3}{2\sqrt{2}\,\MPl\, m_a^2} \ ,  \label{eq:pq_break_general}
\end{align}
where $\delta\tb_{\rm eff}$ is the induced shift of the effective angle. The shift is the slope of the perturbing potential divided by the curvature $m_a^2f_a^2$ of the unperturbed vacuum, as long as the added term is small compared with this curvature. For a canonical axion with $D_a=1$ and $f_a=10^9\,\si{\giga\eV}$, keeping $\abs{\delta\tb_{\rm eff}}\lesssim10^{-10}$ requires $\abs{\lambda\sin\gamma}\lesssim2\times10^{-41}$, which constitutes the axion quality problem.

In the PAx, UV CP conservation fixes these phases. In the CP basis all coefficients are real, and along the light direction $A=0$ the singlet carries the phase $a_3/v_3=-a/(N_gf_a)$. A real operator built from $\Phi_1$ therefore contributes a term $-\epsilon_k\cos(k\,a/f_a)$ with real $\epsilon_k$ of either sign and harmonic $k$. We therefore add general terms $-\epsilon_k\cos(k\,a/f_a+\gamma_k)$ to the axion potential, with $\gamma_k\in\{0,\pi\}$. Operators that contain $\Phi_2$ acquire an additional constant phase from $\langle\Phi_2\rangle$. Expanding the minimization condition to first order in $\Delta\tb$ and $\tb_{\rm eff}$ around the tree-level vacuum $a/f_a=\tb_0$, where $\tb_0\in\{0,\pi\}$ is the CP-conserving branch of~\cref{eq:argdetMu} and $\tb=\tb_0+\Delta\tb$, gives
\begin{align}
\label{eq:PAx_quality_alignment}
\tb_{\rm eff}&\simeq\Delta\tb\left(1-\frac{1}{D_a}\right)+\frac{T}{m_a^2f_a^2} \ ,
\qquad
T\equiv\sum_k k\,\epsilon_k\sin(k\tb_0+\gamma_k) \ ,
\nonumber\\
m_a^2f_a^2&\simeq\Lambda_\text{QCD}^4+\sum_k k^2\epsilon_k\cos(k\tb_0+\gamma_k) \ ,
\end{align}
where $m_a$ is the physical axion mass, $D_a=m_a^2f_a^2/\Lambda_\text{QCD}^4$ keeps its definition from~\cref{eq:PAx_Da_definition} and we require $\abs{k\,\Delta\tb}\ll1$. The second line gives $m_a^2f_a^2$ to the order of~\cref{eq:PAx_quality_alignment}, where the sum includes the dark-QCD term. For $T=0$ the first term is the small-angle limit of~\cref{eq:PAx_Da_exact}.

\Cref{eq:PAx_quality_alignment} separates two kinds of PQ breaking. A term that is extremal at the tree-level vacuum has $T=0$ and only changes $D_a$. It then acts like the dark-QCD contribution and leaves the relation between $\tb_{\rm eff}$, $\Delta\tb$ and $D_a$, and hence the nEDM conditions in~\cref{eq:PAx_Da_nEDM_bound}, unchanged. Such CP-aligned breaking modifies the axion mass but does not constitute a quality problem. This alignment is a consequence of the NB postulate, since the phase $\gamma$ in~\cref{eq:pq_break_general} is arbitrary in a generic axion model, but $\gamma_k\in\{0,\pi\}$. Only the tadpole $T$ shifts the effective angle beyond the relaxation of $\Delta\tb$. Correspondingly, for a fixed $T$ the $\tb$ solution becomes more fine-tuned for light axions with $D_a<1$. If $\tb_0=0$, corresponding to the heavy axion branch, every real $\Phi_1$ operator has $T=0$. If $\tb_0=\pi$, corresponding to the light axion branch of~\cref{eq:PAx_light_branch_tradeoff}, a real operator with harmonic $k$ contributes $T\propto\sin(k\pi)$ and is aligned only for integer $k$.

To identify the leading operators, we use the $\mathbb{Z}_{2n}$ charges in~\cref{table:field_content1}. As stated in~\cref{sec:model}, the requirement $n\geq4$ removes all renormalizable PQ-breaking scalar operators. The leading mixed and pure PQ-breaking operators are
\begin{align}
\label{eq:PAx_quality_operators}
V_{\text{PQ-break}}\supset
\frac{\Phi_1^n\left(c_+\Phi_2+c_-\Phi_2^\dagger\right)}{\MPl^{\,n-3}}
+\frac{c_0\,\Phi_1^{2n}}{\MPl^{\,2n-4}}+\text{h.c.} \ ,
\end{align}
respectively, with real $c_\pm$ and $c_0$. Using $v_3\simeq N_gf_a$ for $v_3\gg v$, see~\cref{eqn:vevs,eqn:decayConstants}, the pure operator is suppressed relative to the mixed one by $\bigl(f_a/\MPl\bigr)^{n}\MPl/v_\text{CP}\ll1$, and hence we focus on the mixed operator. After inserting the vevs from~\cref{eq:NBdefAngModes} along $A=0$, its two terms carry the phases $\mp\alpha_\text{CP}$ and combine into
\begin{align}
\label{eq:PAx_quality_mixed}
V_{\text{PQ-break}}\supset
\frac{\sqrt{2}\,v_\text{CP}}{\MPl^{\,n-3}}\left(\frac{N_gf_a}{\sqrt{2}}\right)^{n}\bigg[&(c_++c_-)\cos\alpha_\text{CP}\cos\left(\frac{n}{N_g}\frac{a}{f_a}\right)
\nonumber\\
&\llap{$+\,$}(c_+-c_-)\sin\alpha_\text{CP}\sin\left(\frac{n}{N_g}\frac{a}{f_a}\right)\bigg] \ ,
\end{align}
The $\sin\alpha_\text{CP}$ term carries the SCPV phase and always contributes to the tadpole $T$. The $\cos\alpha_\text{CP}$ term is CP-aligned for $\tb_0=\pi$ only if $n$ is a multiple of $N_g$. Since both terms have the same amplitude, we bound the induced shift by
\begin{align}
\label{eq:PAx_quality_shift}
\abs{\delta\tb_{\rm eff}}\lesssim\sqrt{2}\,\frac{n}{N_g}\max\left(\abs{c_++c_-},\abs{c_+-c_-}\right)\frac{v_\text{CP}\MPl^{3}}{m_a^2f_a^2}\,\left(\frac{N_gf_a}{\sqrt{2}\,\MPl}\right)^{n} \ .
\end{align}
For $c_\pm$ sufficiently small, the induced $\abs{\delta\tb_{\rm eff}}$ is self-consistent with our analysis shown in~\cref{fig:NB_quality_axion_rescue}.

\Cref{eq:PAx_quality_shift} has the form of the standard quality estimate $\abs{\delta\tb_{\rm eff}}\sim f_a^{N-2}/(\MPl^{N-4}m_a^2)$ for a PQ-breaking operator of dimension $N$~\cite{Kamionkowski:1992mf,Holman:1992us,Barr:1992qq,Ghigna:1992iv}, with $N=n+1$ and one power of $f_a$ replaced by $v_\text{CP}$. Compared with a DFSZ axion protected by a $\mathbb{Z}_N$, whose leading operator $\Phi_1^N$ carries a generic phase, the NB structure has two opposite effects. At fixed operator dimension, the CP-odd breaking is suppressed by $v_\text{CP}/(N_gf_a)$. For given finite $\mathbb{Z}_{2n}$, $\Phi_2$ must carry charge $n$ to allow both Yukawa couplings in~\cref{eq:AnAxYukawasNB}, which lowers the mass dimension of the leading CP-odd operator from $2n$ to $n+1$. The PAx therefore needs  $n+1=N$ for the same DFSZ $\mathbb{Z}_{N}$ protection against Planck-suppressed operators. The CP-odd part cannot be removed by $c_+=c_-$, since a symmetry $\Phi_2\leftrightarrow\Phi_2^*$ enforcing it would also enforce $\mathbf{Y}_\chi=\mathbf{Y}'_\chi$, making $\mathbf{B}$ real and removing the CKM phase. Both terms in~\cref{eq:PAx_quality_alignment} grow as $1/D_a$ for $D_a\ll1$, so that light Pandora axions face enhanced NB and axion quality problems simultaneously, while for $D_a\gtrsim1$, the Planck shift is suppressed, as in heavy-axion models~\cite{Dimopoulos:2016lvn,Agrawal:2017ksf}.

The quality problem and axion-rescue regions in~\cref{fig:NB_quality_axion_rescue} provide the nEDM conditions that we project onto the axion mass--diphoton coupling plane in the next section.

\section{Diphoton couplings of Pandora axions}
\label{sec:pheno}

We now map the \(D_a\) parameters from nEDM constraints onto the observable Pandora axion mass and diphoton coupling plane. We recall that the axion mass was already derived in~\cref{eq:NBAxionMass}, where QCD and dark QCD instanton contributions defined the axion potential. Following Refs.~\cite{Elahi:2023vhu,Kivel:2022rzr}, we are particularly interested in Pandora axions away from the canonical QCD axion mass relation.

At a fixed axion mass, the diphoton coupling of a vanilla QCD axion is
\begin{align}
\label{eq:NBAxionDiPhoton_vanilla}
g_{a\gamma\gamma}^\text{vanilla}(m_a)
&\equiv
\frac{e^2}{8\pi^2}
\left(\frac{E}{N}-1.92\right)
\frac{m_a}{\Lambda_\text{QCD}^2}\ ,
\end{align}
where $E$ and $N$ are the electromagnetic and color anomaly factors, and $E / N = 8/3$ in the DFSZ model~\cite{Dine:1981rt, Zhitnitsky:1980tq}.
The normalized mass $D_a$ is defined in~\cref{eq:PAx_Da_definition}. For the same electromagnetic anomaly coefficient, \cref{eq:NBAxionMass2} gives
\begin{align}
\label{eq:NBAxionDiPhoton}
g_{a\gamma\gamma}
&=
g_{a\gamma\gamma}^\text{vanilla}(m_a)D_a^{-1/2}\ ,
\nonumber\\
D_a
&=
\cos\left(\tb_{\rm eff}\right)
\pm\frac{1}{2}
\left(\frac{N_\xi}{N_g}\right)^2
\left(
\frac{f_a}{f_\text{max}^D}
+\frac{\Lambda_D^4}{\Lambda_\text{QCD}^4}
\right)
\cos\left(
\frac{N_\xi}{N_g}
(\Delta\tb-\tb_{\rm eff})
\right)\ .
\end{align}
Here the two signs correspond to the sign of $\det(\mathcal{M}_u)$, as discussed around~\cref{eq:argdetMu}. The light axion mass branch has $D_a<1$ and lies to the left of the DFSZ line in the $(m_a,g_{a\gamma\gamma})$ plane, while the heavy axion mass branch has $D_a>1$ and lies to its right.

We impose the nEDM limit~\cref{eq:PAx_nEDM_constraint} using the branch boundaries in~\cref{eq:PAx_Da_nEDM_bound}. If the unrelaxed point is already nEDM-safe, there is no heavy-branch upper bound on $D_a$ from this constraint. This does not imply arbitrarily strong relaxation, since $\tb_{\rm eff}$ approaches $\Delta\tb$ on the near-zero heavy branch as $D_a$ becomes large. Conversely, $D_a\ll1$ requires an independently suppressed unrelaxed contribution, as established in~\cref{eq:PAx_rescue_lightening_bound}.

\begin{figure}[tb]

    \centering
    \includegraphics[width = 1.\textwidth]{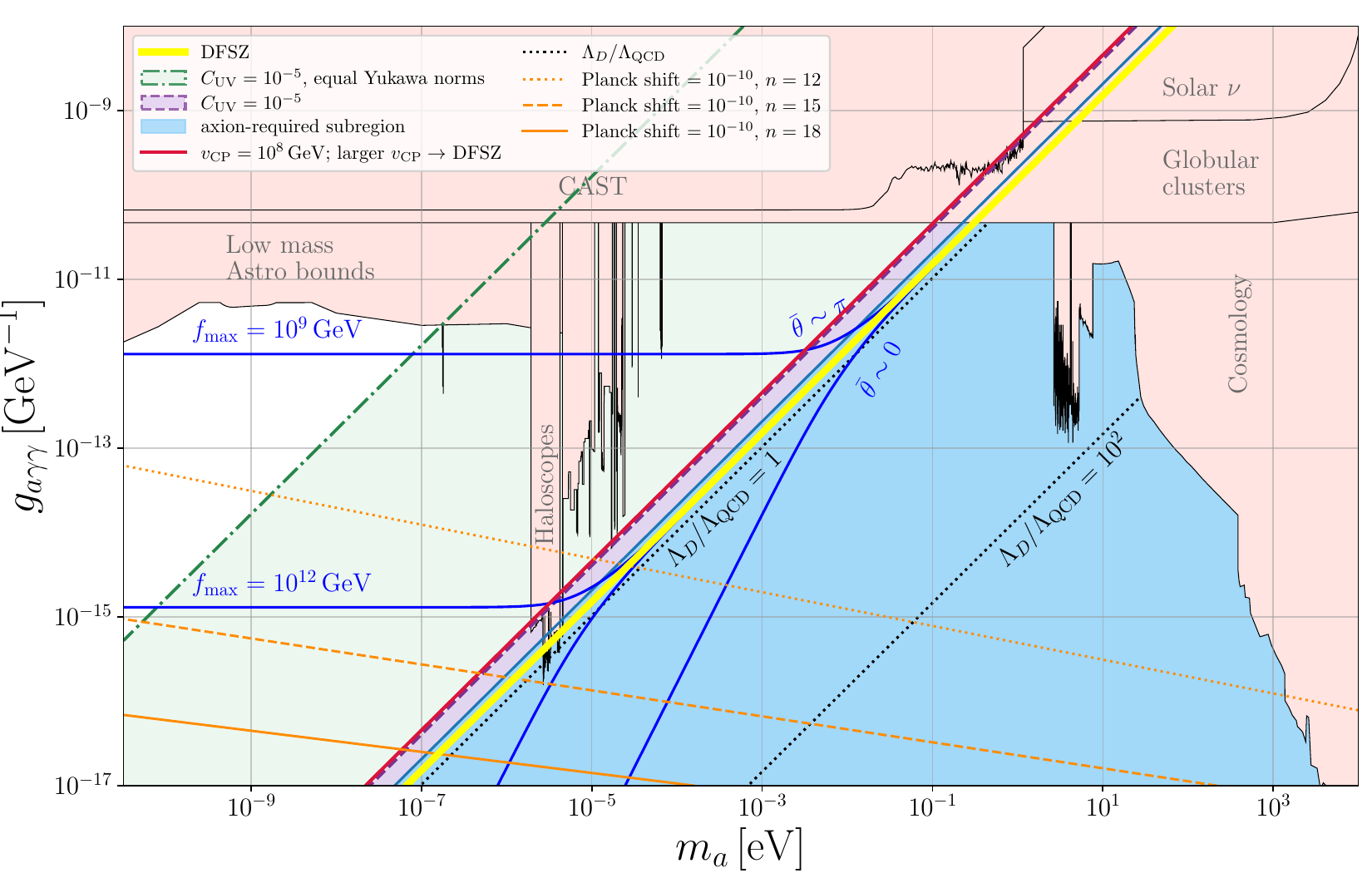}
    \caption[Axion bands of the Nelson--Barr axion model in the $(m_a,g_{a\gamma\gamma})$ plane]{Pandora axion parameter space consistent with the neutron-EDM bound~\cite{Abel:2020pzs}. The yellow line is the DFSZ relation $D_a=1$. The blue region is the subset in which axion relaxation is required for the radiative $C_{\rm UV}=0$ benchmark. The dashed boundary in purple includes the complete nEDM-consistent projection for $C_{\rm UV}=10^{-5}$. The dash-dotted boundary in green additionally imposes equal Yukawa-vector norms, which cancel the leading-log contribution in~\cref{eq:NBLoopcontribution}. These projections also include values of $v_\text{CP}$ for which no axion relaxation is required. The red contour is the light-branch boundary at $v_\text{CP}=10^8~\si{\giga\eV}$ in the equal-norm, $C_{\rm UV}=10^{-5}$ benchmark. Larger $v_\text{CP}$ moves this boundary toward the DFSZ line. Black dotted curves show $\Lambda_D/\Lambda_\text{QCD}$ and blue curves show $f_\text{max}^D$. Orange lines mark where the shift in~\cref{eq:PAx_quality_shift} from the leading Planck-suppressed operators allowed by the $\mathbb{Z}_{2n}$ symmetry reaches $10^{-10}$, namely for $n=12,15,18$, with $v_\text{CP}=10^{10}~\si{\giga\eV}$ and $\max\left(\abs{c_++c_-},\abs{c_+-c_-}\right)=2$. Below each line the symmetry does not protect the region. Experimental exclusions in pink are taken from Ref.~\cite{AxionLimits}.
    }
    \label{fig:NB_moneyPlot}
\end{figure}

\Cref{fig:NB_moneyPlot} projects these conditions onto the axion mass--diphoton plane using the scalar and VLQ baseline in~\cref{eq:PAx_moneyPlot_benchmark}, with the UV and flavor assumptions specified for each projection. The calculation retains the direct up-quark EDM.

For each set of assumptions, \cref{eq:NBLoopcontribution,eq:NBSCPDimOperators} first determine $\Delta\tb(v_\text{CP})$. After the direct up-quark EDM is included, the nEDM limit in~\cref{eq:PAx_total_nEDM_main} fixes the largest allowed $\lvert\tb_{\rm eff}\rvert$. \Cref{eq:PAx_Da_nEDM_bound} maps this pair of angles to the light- and heavy-branch boundaries at fixed $v_\text{CP}$.
\begin{samepage}
Their projection over the scan in~\cref{eq:PAx_moneyPlot_benchmark} is
\begin{align}
D_a^\text{min}
&=\min_{v_\text{CP}}D_{a,\pi}^\text{min}(v_\text{CP})\ ,
&
D_a^\text{max}
&=\max_{v_\text{CP}}D_{a,0}^\text{max}(v_\text{CP})\ ,
&
D_a^\text{min}\leq D_a\leq D_a^\text{max}\ .
\label{eq:PAx_Da_scan_projection}
\end{align}
\end{samepage}

Here $D_{a,0}^\text{max}=\infty$ whenever the NB-only estimate is already nEDM-safe. Only scales for which the direct dipole lies below the nEDM limit enter these extrema. For the dark-blue subset we additionally require $\lvert d_n^{\rm NB}\rvert_{\rm scan}>d_n^{\rm exp}$, so that axion relaxation is actually necessary. A constant-$D_a$ boundary becomes a diagonal contour in~\cref{fig:NB_moneyPlot}, and at fixed $f_a$ its displacement from the DFSZ mass is $m_a/m_a^\text{DFSZ}=\sqrt{D_a}$.

The three geometrically nested regions correspond to different assumptions rather than successive constraints on the same parameter point. For the blue radiative benchmark, $C_{\rm UV}=0$ and generic unequal Yukawa norms generate $\Delta\tb$ solely through~\cref{eq:NBLoopcontribution}. At the edge of the axion-required range, approached from above, $\lvert\Delta\tb\rvert=\lvert\tb_{\rm eff}\rvert\simeq1.2\times10^{-10}$. Consequently, \cref{eq:PAx_Da_nEDM_bound} gives $D_a^\text{min}=1/2$ and $D_a^\text{max}\to\infty$, yielding the blue interval $D_a\in[1/2,\infty)$.

For the dashed $C_{\rm UV}=10^{-5}$ region with generic Yukawa-norm splitting, $\Delta\tb$ contains both the loop and UV contributions, and all nEDM-consistent scales are retained, including those that do not require relaxation. The smallest light-branch boundary occurs at $v_\text{CP}\simeq8.0\times10^7~\si{\giga\eV}$, where $\lvert\Delta\tb\rvert=1.80\times10^{-11}$ and the negligible direct dipole allows $\lvert\tb_{\rm eff}\rvert\leq1.20\times10^{-10}$. This gives
$D_a^\text{min}=0.131$, or $m_a/m_a^\text{DFSZ}=0.361$. Since the same scan also contains points that satisfy the nEDM bound before relaxation, the heavy branch is unbounded and $D_a^\text{max}=\infty$.

Finally, equal Yukawa-vector norms cancel the leading-log term because~\cref{eq:NBLoopcontribution} is proportional to $\lvert\mathbf Y'_\chi\rvert^2-\lvert\mathbf Y_\chi\rvert^2$. For the dash-dotted region, $\Delta\tb$ is therefore set only by the retained $C_{\rm UV}=10^{-5}$ contribution. Its minimum occurs at $v_\text{CP}\simeq2.1\times10^3~\si{\giga\eV}$, where $\lvert\Delta\tb\rvert=6.3\times10^{-21}$ and the nEDM limit, after including the direct dipole, permits $\lvert\tb_{\rm eff}\rvert\leq8.0\times10^{-11}$. The resulting interval is $D_a\in[7.8\times10^{-11},\infty)$, corresponding to a minimum mass ratio $m_a/m_a^\text{DFSZ}=8.8\times10^{-6}$. This large light-axion extension is conditional on both the Yukawa texture and the suppressed UV coefficient.

The projections in~\cref{fig:NB_moneyPlot} also determine the order of the discrete symmetry required by the axion-quality estimate in~\cref{subsec:pqsymm}. To indicate the effect $\abs{\delta\tb_{\rm eff}}$ from~\cref{eq:PAx_quality_shift}, we show, for $v_\text{CP} = 10^{10}\,\si{\giga\eV}$, $\max\left(\abs{c_++c_-},\abs{c_+-c_-}\right)=2$, and $n = 12$, $15$, and $18$ the maximum $f_a$ that satisfies $\abs{\delta\tb_{\rm eff}} < 10^{-10}$ as orange lines.  For fixed $n$, larger $f_a$, corresponding to smaller $g_{a \gamma \gamma}$, would increase the Planck-suppressed operator and violate the requirement of $\abs{\delta\tb_{\rm eff}} < 10^{-10}$.

The signal regions in~\cref{fig:NB_moneyPlot} are computed without Planck-suppressed scalar operators. Since CP-aligned contributions only shift $D_a$, these regions are robust wherever the tadpole $T$ in~\cref{eq:PAx_quality_alignment} is negligible, which holds over the full plotted range for $n\geq21$. The dark-sector contours additionally assume that dark QCD dominates the CP-aligned contribution to $D_a$. The requirement $n\geq21$ ensures sufficient suppression of Planck-scale breaking over the full plotted range and does not single out a unique minimal UV completion.

An axion measurement determines $D_a$ once $m_a$ and $f_a$ are known. Together with an nEDM measurement, the relations in~\cref{eq:PAx_nEDM_constraint,eq:PAx_Da_nEDM_bound} then constrain the pre-relaxation angle $\Delta\tb$ and hence the loop invariant and UV coefficient. This inference remains conditional on the direct-dipole contribution and on the branch of the axion potential.

Direct searches constrain the physical vector-like-quark mass $M_\chi$, with a representative lower limit near $1.4~\si{TeV}$ from $Zt$ and $ht$ final states~\cite{Perez:2020dbw}. They do not directly impose $v_\text{CP}\geq1.4~\si{TeV}$ unless $M_\chi\simeq v_\text{CP}$ is assumed. Increasing $v_\text{CP}$ or lowering $\Lambda$ enhances the UV quality problem through $v_\text{CP}^2/(m_\chi\Lambda)$.

We finally revisit the tension between Nelson--Barr models and leptogenesis discussed in Ref.~\cite{Asadi:2022vys}. Spontaneous CP violation can produce stable domain walls~\cite{McNamara:2022lrw}. If SCPV occurs before inflation so that the walls are diluted, thermal leptogenesis motivates~\cite{Davidson:2002qv}
\begin{align}
\label{eq:vCPBoundCosmology}
v_\text{CP}\geq T_\text{reh}\gtrsim 10^{8-10}\, \si{GeV} \ ,
\end{align}
where $T_\text{reh}$ is the reheating temperature~\cite{Asadi:2022vys}. In the conventional benchmark $m_\chi\sim M_\chi\sim v_\text{CP}$, such large $v_\text{CP}$ can induce an excessive strong CP phase through the dimension-five operators in~\cref{eq:NBSCPDimOperators}. Ref.~\cite{Asadi:2022vys} addresses this problem with an additional Abelian chiral gauge symmetry that forbids these operators.

The Pandora axion provides a complementary benchmark-dependent possibility. In the separated-threshold scenario, the red contour in~\cref{fig:NB_moneyPlot} shows the nEDM-safe light-branch boundary at $v_\text{CP}=10^8~\si{\giga\eV}$ when $C_{\rm UV}=10^{-5}$ and the leading-log loop term is canceled by equal Yukawa-vector norms. It reaches $D_a=0.104$, corresponding to $m_a/m_a^\text{DFSZ}=0.322$. For larger $v_\text{CP}$ the UV contribution grows and the allowed boundary moves toward the DFSZ relation. Thus axion relaxation can reconcile the reheating requirement with the nEDM bound in this suppressed-UV benchmark, provided that the nonrelaxable direct-dipole contribution remains below its experimental limit.

\section{Conclusion}
\label{sec:conclusions}

In this work, we presented the Pandora axion, a UV-complete model based on the anarchic axion~\cite{Elahi:2023vhu} that synergistically combines the PQ mechanism with the NB approach to the strong CP problem. The construction embeds the anarchic axion framework into a CP-conserving UV theory, where CP violation arises spontaneously through the vev of a singlet scalar $\Phi_2$, following the BBP structure~\cite{Bento:1990wv}, and is communicated to the weak sector via a vector-like quark $\chi$.

A central feature of the model is the inclusion of a dark $SU(N)_D$ gauge sector with scale $\Lambda_D$, whose instanton effects softly break the PQ symmetry and generate new contributions to the axion potential. These contributions modify the canonical QCD axion mass
relation in a controlled manner, with the deviation governed by the ratio
$\Lambda_D / \Lambda_{\text{QCD}}$. The normalized mass $D_a$ connects these dynamics to the nEDM budget through~\cref{eq:PAx_Da_nEDM_bound}. As illustrated in~\cref{fig:NB_quality_axion_rescue,fig:NB_moneyPlot}, the accessible mass range depends on the pre-relaxation strong CP angle and the direct dipole. Parametrically light masses require independent flavor or UV suppression, while an unbounded heavy branch occurs only when the unrelaxed point already satisfies the nEDM bound.

The NB structure also shapes the quality of the axion solution. Protection against Planck-suppressed PQ breaking over the full range of~\cref{fig:NB_moneyPlot} requires a large $\mathbb{Z}_{2n}$ symmetry with $n\geq21$, about twice the order needed for a DFSZ axion. In return, UV CP conservation aligns all CP-even PQ breaking with the NB vacuum, so that such breaking only modifies the axion mass and leaves the nEDM predictions unchanged, and only operators carrying the SCPV phase threaten the solution.

We performed a detailed analysis of the corrections to $\tb$ arising from loop effects and higher-dimensional operators. The leading-log loop term is controlled by the scalar inverse-Hessian invariant and the difference of the two Yukawa-vector norms, while the UV term is controlled by $C_{\rm UV}$ and $v_\text{CP}^2/(m_\chi\Lambda)$. Where the direct up-quark dipole is itself below the experimental limit, the Pandora axion can relax the theta contribution to an nEDM-safe value. The available mass range consequently depends on scalar and flavor alignment, the UV texture, and the dark QCD scale $\Lambda_D$.

This mechanism exhibits a structural trade-off. On the light branch, points that require axion rescue satisfy $D_a^{\min}>1/2$ and therefore remain within a factor $\sqrt{2}$ of the DFSZ mass, whereas parametrically lighter axions require the unrelaxed Nelson--Barr contribution to be nEDM-safe through independent flavor and UV suppression.

This dynamical relaxation offers a benchmark-dependent way to address the tension between Nelson--Barr models and cosmological constraints from leptogenesis and domain wall stability. Whereas conventional Nelson--Barr models with $v_\text{CP}\gtrsim10^{8\text{--}10}~\text{GeV}$ can produce an excessive strong CP phase from dimension-five operators~\cite{Asadi:2022vys,Davidson:2002qv}, the separated-threshold benchmark remains viable at $v_\text{CP}=10^8~\si{\giga\eV}$ for $C_{\rm UV}=10^{-5}$ and equal Yukawa-vector norms. Larger $v_\text{CP}$ drives the allowed axion relation back toward the DFSZ line.

The phenomenological predictions of the model are summarized in the $(m_a, g_{a\gamma\gamma})$ parameter space, as shown in~\cref{fig:NB_moneyPlot}. The Pandora axion populates an expanded region beyond the canonical QCD axion band, with the accessible parameter space determined by the dark QCD scale and the magnitude of radiative CP-violating corrections. In the low-mass regime, future haloscope experiments will probe significant portions of this parameter space, while heavier Pandora axions may leave signatures accessible to colliders. An experimental observation of an axion deviating from the canonical QCD axion band could therefore serve as evidence for the Pandora axion construction.

Several directions for future investigation remain open. These include a
detailed study of the cosmological production mechanisms and relic
abundance of the Pandora axion across its extended mass range, and a
systematic analysis of the dark QCD sector's phenomenology, including
potential signatures from the dark confinement phase transition.
Furthermore, as recently shown in Ref.~\cite{Dine:2024bxv}, light
scalars constituting dark matter in NB models induce periodic time
variation of the CKM matrix elements. Investigating whether the Pandora axion
or the light scalar degrees of freedom in our model give rise to
analogous signatures offers a promising connection to precision
measurements with quantum sensors such as nuclear clocks.

\begin{acknowledgments}
This work is supported by the Cluster of Excellence {\em Precision Physics, Fundamental Interactions and Structure of Matter\/} (PRISMA${}^{++}$ -- EXC~2118/2) within the German Excellence Strategy (project ID 390831469).
\end{acknowledgments}

\bibliographystyle{JHEP}

\bibliography{quotations2}

\appendix

\setcounter{equation}{0}
\setcounter{figure}{0}
\makeatletter
\renewcommand{\theequation}{S\arabic{equation}}
\renewcommand{\thefigure}{S\arabic{figure}}

\newpage

\section{Appendix}
\label{sec:appendix}

The appendix collects technical material used in the main text. We first construct the Goldstone basis that identifies the axion $a$ and the heavy pseudoscalar $A$. We then spell out the one-loop Nelson--Barr matching used for $\Delta\tb$ and finally detail the direct one-loop contribution to the nEDM from the CP-violating scalar sector.

\subsection{Goldstone Basis}
\label{sec:GoldstoneBasis}

In this appendix we construct the orthogonal CP-odd basis used in the
main text and prove that the electroweak Goldstone drops out of every
angular interaction, the $C_\lambda$ term lifts only $A$, and the
remaining anomaly arguments take the forms used in the QCD and
dark-QCD potentials.

From~\cref{eq:NBdefAngModes}, the CP-odd fields relevant for this
construction are $a_{1,2,3}$.  The field
$\Phi_2$ is neutral under $U(1)_{PQ}$, so its angular mode $a_4$ does
not enter the PQ Goldstone direction and is instead lifted by
$V_{\text{SCPV}}$.  We rotate $(a_1,a_2,a_3)$ into the neutral
electroweak Goldstone $G$, the axion $a$, and the orthogonal
pseudoscalar $A$ according to
\begin{align}
    \begin{pmatrix}
    G\\a\\A
    \end{pmatrix}=
    \begin{pmatrix}
    s_\phi &-c_\phi &0 \\
    c_\phi c_\beta &s_\phi c_\beta &-s_\beta \\
    c_\phi s_\beta &s_\phi s_\beta &c_\beta
    \end{pmatrix}
    \begin{pmatrix}
    a_1\\a_2\\a_3
    \end{pmatrix} \ ,
    \label{eqn:mixingmatrix}
\end{align}
where $s_x\equiv\sin x$, $c_x\equiv\cos x$,
$\tan\phi=v_1/v_2$, and $\tan\beta=v_A/v_a$.  Here $v_a$ and
$v_A$ denote the geometric Goldstone normalization scales.  The vev
relations implied by orthogonality are
\begin{equation}
\label{eqn:vevs}
    v_1=v\sin{\phi}\, , \quad v_2=v\cos{\phi}\, , \quad v_3=v_a\sin{\beta}=v_A\cos{\beta}\, , \quad v_a\cos\beta=v\sin\phi\cos\phi \ .
\end{equation}
The anomaly-normalized decay constants entering the QCD and dark-QCD
anomalies in~\cref{eq:LQCD,eq:LDarkAnomaly} are
\begin{align}
    f_a\equiv\frac{v_a}{N_g}\ ,\qquad
    f_A\equiv\frac{v_A}{N_g}\ ,\qquad
    \delta\equiv\frac{f_A}{f_a}=\frac{v_A}{v_a}=\tan\beta\ ,
    \label{eqn:decayConstants}
\end{align}
with $N_g=3$.  In particular, the phase combinations appearing in
the scalar potential and in the QCD and dark-QCD anomalies become
\begin{align}
    \frac{a_1}{v_1}+\frac{a_2}{v_2}
    &=\frac{1}{N_g}\left(\frac{a}{f_a}
      +\delta^2\frac{A}{f_A}\right)\ ,
    \nonumber\\
    \frac{a_3}{v_3}
    &=-\frac{1}{N_g}\left(\frac{a}{f_a}
      -\frac{A}{f_A}\right)\ ,
    \nonumber\\
    \sum_{i=1}^3\frac{a_i}{v_i}
    &=\frac{1+\delta^2}{N_g}\frac{A}{f_A}\ .
    \label{eqn:angularCombinations}
\end{align}
Since the $\mathbb{Z}_{2n}$ charges with $n\geq4$ forbid all other
renormalizable PQ-breaking scalar operators, the $C_\lambda$ interaction introduced in
\cref{eq:general_potential_breaking} lifts $A$ but leaves $a$ massless
at the renormalizable perturbative level. Non-renormalizable PQ-breaking
operators are discussed in~\cref{subsec:pqsymm}.  Combining it with the QCD contribution
in~\cref{eq:NBaxionQCDcontribution} and the dark-QCD contribution
in~\cref{eq:NBaxionDarkContribution}, the angular potential before
integrating out $A$ is
\begin{align}
    V_\text{ang}={}&
    -\frac{C_\lambda}{\sqrt{2}}
    \left[\prod_{i=1}^3(v_i+h_i)\right]
    \cos\left(\frac{1+\delta^2}{N_g}\frac{A}{f_A}\right)
    \nonumber\\
    &-\Lambda_\text{QCD}^4
    \cos\left[\tb-\left(\frac{a}{f_a}
    +\delta^2\frac{A}{f_A}\right)\right]
    \nonumber\\
    &-\frac{1}{2}\left(\Lambda_D^4+m_\xi\Lambda_\text{inst}^3\right)
    \cos\left[\frac{N_\xi}{N_g}\left(\frac{a}{f_a}
    -\frac{A}{f_A}\right)\right] \ .
    \label{eqn:scalarPotential}
\end{align}
In the last two lines the radial modes have been set to their vevs.
The sign of the dark term follows the determinantal-Lagrangian
convention in~\cref{eq:NBaxionDarkContribution}.  None of the angular
arguments depends on $G$ or on the auxiliary angle $\phi$, as
required.  The remaining useful relations are
\begin{equation}
    \tan^2\beta=\delta^2 \ , \quad \sec^2\beta=1+\delta^2 \ , \quad v_1v_2=\frac{vv_a}{\sqrt{1+\delta^2}} \ , \quad v_3=\frac{v_A}{\sqrt{1+\delta^2}} \ .
\end{equation}

\subsection{One-loop Nelson--Barr matching in the Pandora Axion model}
\label{app:PAxOneLoopMatching}

The goal of this subsection is justification of the PAx leading-log expression in~\cref{eq:NBLoopcontribution},
\begin{align*}
    \Delta\tb_{\rm loop}
    &\equiv
    \frac{v_\text{CP}^2}{16\pi^2}
    \left(
        |\textbf{Y}_{\chi}'|^2
        -
        |\textbf{Y}_{\chi}|^2
    \right)
    \frac{1}{\det\left[\partial^2 V\right]}
    \log\left(\frac{\Lambda_{\rm CP}}{M_\chi}\right)
    \\
    &\quad\times
    \Bigg[
    s_\alpha c_\alpha
    \left(
        \lambda_+ \left[\partial^2 V\right]_{22}
        -
        \lambda_- \left[\partial^2 V\right]_{11}
    \right)
    -
    \left(
        \lambda_- s_\alpha^2
        -
        \lambda_+ c_\alpha^2
    \right)
    \left[\partial^2 V\right]_{12}
    \Bigg] \ .
\end{align*}
We adopt the general Nelson--Barr result in Eq.~(112) of Ref.~\cite{Alves:2025owr},
\begin{align}
    \label{eq:ANLeadingLog}
    \bar\theta\left(M_{\rm VLQ}\right)
    =
    -\frac{1}{8\pi^2}
    u_\ell\gamma_{\ell j}
    \left(M^{-2}\right)_{ji}u_k
    \Im\operatorname{tr}
    \left[\mathcal F_i\mathcal F_k^\dagger\right]
    \log\left(\frac{M_{\rm VLQ}}{\Lambda_{\rm cp}}\right) \ ,
\end{align}
where the result is written in the notation of the reference. Their $s_i+u_i$ are arbitrary real CP-breaking scalars written as fluctuations $s_i$ about vacuum expectation values $u_i$, $M^2$ is their real mass-squared matrix, $\gamma_{ij}$ is their quadratic portal to the SM Higgs, and $\mathcal F_i$ are their CP-basis Yukawa matrices to the vector-like and SM quarks.  The factor $u_\ell\gamma_{\ell j}(M^{-2})_{ji}u_k$ is the scalar coefficient, while $\Im\operatorname{tr}[\mathcal F_i\mathcal F_k^\dagger]$ is the CP-odd Yukawa coefficient.  The repeated real-scalar indices $i,k$ are contracted between them.  The Yukawa coefficient is antisymmetric under $i\leftrightarrow k$, so only the antisymmetric part of the scalar coefficient contributes.

The PAx model contains an up-type vector-like quark and two real scalar directions supplied by the complex field $\Phi_2$.  The dictionary from Ref.~\cite{Alves:2025owr} to our notation is
\begin{alignat}{3}
    d_R &\rightarrow u_R \ , &\qquad
    H &\rightarrow H_1 \ , &\qquad
    B &\rightarrow \chi \ , \nonumber \\
    Y^d &\rightarrow Y^u \ , &\qquad
    \mathcal M^{Bd} &\rightarrow \mathcal M^{\chi u}=\textbf{B}^T \ , &\qquad
    \mathcal M^B &\rightarrow m_\chi \ , \nonumber\\
    M^B &\rightarrow M_\chi \ , &\qquad
    M_{\rm VLQ} &\rightarrow M_\chi \ , &\qquad
    \bar\theta\left(M_{\rm VLQ}\right) &\rightarrow \Delta\tb_{\rm loop} \ , \nonumber\\
    s_i &\rightarrow\delta\varphi_i \ , &\qquad
    u_i &\rightarrow\left\langle\varphi_i\right\rangle \ , &\qquad
    \gamma_{ij} &\rightarrow\Gamma^{(1)}_{ij} \ , \nonumber\\
    \left(M^{-2}\right)_{ij}
    &\rightarrow\left(M_S^{-2}\right)_{ij} \ , &\qquad
    \Lambda_{\rm cp} &\rightarrow\Lambda_{\rm CP} \ , &\qquad
    \mathcal F_i &\rightarrow\mathcal F_i \ ,
\end{alignat}
where $\delta\varphi_i$, $\langle\varphi_i\rangle$, $\Gamma^{(1)}_{ij}$, $M_S^2$, and $\mathcal F_i$ are the PAx quantities to be identified explicitly below. Completing the adaptation requires more than just relabeling these quantities.  We must rewrite the PAx Yukawa interaction after expanding $\Phi_2$ about its vacuum in the form $\bar\chi_L(\mathcal M^{\chi u}+\mathcal F_i\delta\varphi_i)u_R$, and rewrite the $H_1$--$\Phi_2$ portal in the form $\frac12|H_1|^2\varphi_i\Gamma^{(1)}_{ij}\varphi_j$.  These reformulations identify $\mathcal F_i$ and $\Gamma^{(1)}_{ij}$, while the scalar Hessian identifies $M_S^2$. We hence carry out the required reformulations and identifications and evaluate the scalar and Yukawa contraction that produces the target expression.  We then discuss the physical threshold entering the logarithm, its parametric scaling, and the regime in which the result applies. From this point onward we use only the PAx notation displayed on the right-hand side of this dictionary.

We start with the required PAx reformulations and identifications.  Reusing the Cartesian fields already defined in~\cref{eq:Phi2Hessian}, we get
\begin{align}
    \varphi_i
    &\equiv
    \left(\sqrt{2}\,\mathrm{Re}\Phi_2,\sqrt{2}\,\mathrm{Im}\Phi_2\right)_i
    =
    \left\langle\varphi_i\right\rangle+\delta\varphi_i \ ,
    \\
    \left\langle\boldsymbol\varphi\right\rangle
    &=
    v_{\rm CP}
    \begin{pmatrix}
        \cos\alpha_{\rm CP}\\
        \sin\alpha_{\rm CP}
    \end{pmatrix} \ .
\end{align}
The vacuum vector is the Cartesian form of $\langle\Phi_2\rangle=v_{\rm CP}e^{i\alpha_{\rm CP}}/\sqrt{2}$ introduced in~\cref{eq:NBdefAngModes} and used in~\cref{sec:GoldstoneBasis}.  The $\delta\varphi_i$ are Cartesian fluctuations about this vacuum, not an additional set of radial modes.  Near the vacuum they are linear combinations of the previously introduced radial and angular fields $h_4$ and $a_4$.

For the compact expression used in~\cref{eq:NBLoopcontribution}, we identify $M_S^2$ with the $2\times 2$ Hessian of the PAx potential in the $(\varphi_1,\varphi_2)$ directions.  The corresponding zero-momentum propagator is $M_S^{-2}$.  If mixing with the radial modes of $H_1$, $H_2$, or $\Phi_1$ is retained, $M_S^{-2}$ must instead be replaced by the appropriate block of the inverse full scalar mass matrix, equivalently by the Schur-complement inverse in the $\Phi_2$ sector.

We next match the two vertices connected by this propagator.  Expanding the Yukawa interaction in~\cref{eq:AnAxYukawasNB} gives
\begin{align}
    -\mathcal{L}
    \supset
    \bar{\chi}_L\left(\mathcal{M}^{\chi u}+\mathcal{F}_i\delta\varphi_i\right)u_R
    +m_\chi\bar{\chi}_L\chi_R
    +\hc\ ,
\end{align}
with
\begin{align}
    \mathcal{F}_1
    =
    \frac{\left(\textbf{Y}_{\chi}+\textbf{Y}_{\chi}'\right)^T}{\sqrt{2}}\ ,
    \qquad
    \mathcal{F}_2
    =
    \frac{i\left(\textbf{Y}_{\chi}-\textbf{Y}_{\chi}'\right)^T}{\sqrt{2}}\ ,
    \qquad
    \mathcal{M}^{\chi u}
    =
    \mathcal{F}_i\left\langle\varphi_i\right\rangle
    =
    \textbf{B}^T\ .
\end{align}
The second vertex comes from the scalar portal to the Higgs doublet $H_1$,
\begin{align}
    V
    \supset
    \frac12 |H_1|^2 \varphi_i\Gamma^{(1)}_{ij}\varphi_j
    \supset
    |H_1|^2\left(
        \frac12 \delta\varphi_i\Gamma^{(1)}_{ij}\delta\varphi_j
        +\left\langle\varphi_i\right\rangle
        \Gamma^{(1)}_{ij}\delta\varphi_j
    \right) \ ,
\end{align}
where we drop additional irrelevant terms.
For the potential in~\cref{eq:general_potential,eq:potentialSCPV}, the $H_1$ portal matrix in this CP basis is
\begin{align}
    \Gamma^{(1)}
    =
    \begin{pmatrix}
        \lambda_+ & 0\\
        0 & \lambda_-
    \end{pmatrix} \ ,
    \qquad
    \lambda_\pm\equiv\lambda_{14}\pm2\lambda_{341} \ .
\end{align}
The off-diagonal entry is absent because it would come from the CP-odd portal $i|H_1|^2(\Phi_2^2-(\Phi_2^*)^2)$, which is not allowed by the CP-symmetric Nelson--Barr starting point.  This does not imply that the scalar propagator is diagonal: the full real-scalar mass matrix $M_S^2$ must still be used in the leading-log contraction.

Substituting these identifications into~\cref{eq:ANLeadingLog} gives
\begin{align}
    \label{eq:PAxLeadingLogMatched}
    \Delta\tb_{\rm loop}
    =
    \frac{1}{8\pi^2}
    \left\langle\varphi_\ell\right\rangle
    \Gamma^{(1)}_{\ell j}
    \left(M_S^{-2}\right)_{ji}
    \left\langle\varphi_k\right\rangle\,
    \Im\left[\mathcal F_i\mathcal F_k^\dagger\right]
    \log\left(\frac{\Lambda_{\rm CP}}{M_\chi}\right) \ .
\end{align}
Here $\langle\varphi_i\rangle$ supplies the scalar vacuum expectation values, $\Gamma^{(1)}_{ij}$ supplies the $H_1$ portal, $M_S^{-2}$ propagates the heavy real scalars, and $\mathcal F_i$ are the CP-basis Yukawa row vectors coupling $\delta\varphi_i$ to $\bar\chi_Lu_R$.  The trace over vector-like-quark flavor in the general expression is trivial because PAx contains one $\chi$.  All scalar and quark-flavor indices are contracted, so the coefficient is unchanged under simultaneous real-scalar basis rotations and quark-flavor basis transformations, while its imaginary part makes it CP odd.

For the two real components of $\Phi_2$, the only independent CP-odd Yukawa contraction is
\begin{align}
    \Im\left[\mathcal{F}_1\mathcal{F}_2^\dagger\right]
    =
    \frac{
        |\textbf{Y}_{\chi}'|^2
        -
        |\textbf{Y}_{\chi}|^2
    }{2}
    =
    -\Im\left[\mathcal{F}_2\mathcal{F}_1^\dagger\right] \ .
\end{align}
The diagonal contractions are real.  Writing $H_{ab}\equiv[\partial^2V]_{ab}$, the inverse propagator in this truncation is
\begin{align}
    M_S^{-2}
    =
    \frac{1}{\det[\partial^2V]}
    \begin{pmatrix}
        H_{22} & -H_{12}\\
        -H_{12} & H_{11}
    \end{pmatrix} \ ,
\end{align}
where the Hessian entries are defined in~\cref{eq:Phi2Hessian,eq:Phi2HessianEntries}.  Substituting this inverse propagator and the Yukawa contraction into~\cref{eq:PAxLeadingLogMatched} gives
\begin{align}
    \Delta\tb_{\rm loop}
    = &
    \frac{v_\text{CP}^2}{16\pi^2}
    \left(
        |\textbf{Y}_{\chi}'|^2
        -
        |\textbf{Y}_{\chi}|^2
    \right)
    \frac{1}{\det\left[\partial^2 V\right]}
    \log\left(\frac{\Lambda_{\rm CP}}{M_\chi}\right) \times \nonumber\\
    &\Bigg[
    s_\alpha c_\alpha
    \left(
        \lambda_+ \left[\partial^2 V\right]_{22}
        -
        \lambda_- \left[\partial^2 V\right]_{11}
    \right)
    -
    \left(
        \lambda_- s_\alpha^2
        -
        \lambda_+ c_\alpha^2
    \right)
    \left[\partial^2 V\right]_{12}
    \Bigg] \ , \label{eq:NBLoopcontribution_appendix}
\end{align}
Equation~\eqref{eq:NBLoopcontribution_appendix} is the direct form used in~\cref{eq:NBLoopcontribution} and therefore completes the stated matching.  It contains no new model parameters beyond those already appearing in the scalar potential and Yukawa sector.

With the adoption complete, we turn to the interpretation of its logarithm and its domain of validity.  Although $m_\chi$ enters the CP-basis Lagrangian as the coefficient of $\bar\chi_L\chi_R$, it does not in general set the heavy-quark threshold: after CP breaking, mixing through $\textbf B^T$ gives the physical heavy singular value $M_\chi^2\simeq m_\chi^2+\textbf B^\dagger\textbf B$ as in~\cref{eq:PAx_Mchi}.

The main text uses~\cref{eq:NBLoopcontribution_appendix} only in the separated-threshold regime, where all physical CP-breaking scalar eigenstates have masses of order $\Lambda_{\rm CP}$ and are heavy compared with the vector-like quark,
\begin{align}
    M_\chi\ll\Lambda_{\rm CP}\sim v_{\rm CP} \ .
\end{align}
In this regime, the Nelson--Barr relation in~\cref{eq:PAx_Ychi_hierarchy} gives parametrically $y_\chi\sim M_\chi/v_{\rm CP}$, up to angular factors and barring cancellations in $\textbf B$.  For fixed scalar couplings and mass ratios, and a generic Yukawa texture with $|\mathbf Y_\chi'|^2-|\mathbf Y_\chi|^2=\mathcal O(y_\chi^2)$, the leading-log correction in~\cref{eq:NBLoopcontribution_appendix} is proportional to $y_\chi^2\log(\Lambda_{\rm CP}/M_\chi)$.  Using $y_\chi\sim M_\chi/v_{\rm CP}$ and $\Lambda_{\rm CP}\sim v_{\rm CP}$ gives the scaling $(M_\chi/v_{\rm CP})^2\log(v_{\rm CP}/M_\chi)$.  We remark that if instead $M_\chi$ and the scalar masses are taken comparable, the large logarithm is absent and the separated-threshold expression must be replaced by the appropriate finite one-step loop functions.

\subsection{Direct contributions to nEDM}
\label{sec:nedm_direct_contribution}
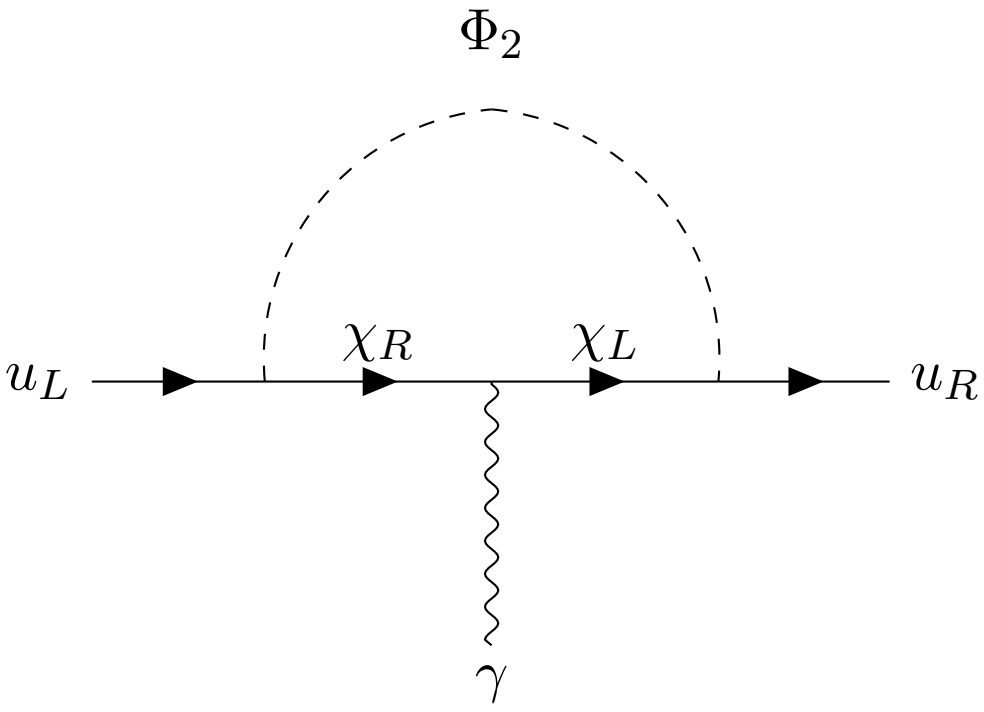
\begin{figure}[tb]
   \centering
    \begin{tikzpicture}
        \begin{feynman}
            \vertex (u1) at (-3, 0) {\(u_L\)};
            \vertex (v1) at (-1.5, 0);
            \vertex (mid) at (0, 0);
            \vertex (v2) at (1.5, 0);
            \vertex (u2) at (3, 0) {\(u_R\)};
            \vertex (phi) at (0, 1.8);
            \node at (0, 2.3) {\(\Phi_2\)};
            \vertex (gamma) at (0, -2) {\(\gamma\)};

            \diagram* {
                (u1) -- [fermion] (v1) -- [fermion, edge label=\(\chi_R\)] (mid) -- [fermion, edge label=\(\chi_L\)] (v2) -- [fermion] (u2),
                (v1) -- [scalar, quarter left] (phi) -- [scalar, quarter left] (v2),
                (mid) -- [photon] (gamma),
            };
        \end{feynman}
    \end{tikzpicture}
    \caption[One loop diagram contribution to the up quark EDM in the Nelson--Barr model]{Feynman diagram for the direct one-loop contribution to the up quark EDM mediated by the CP-violating scalar $\Phi_2$ and the vector-like quark $\chi$.}
    \label{fig:direct_nEDM}
\end{figure}

Beyond the radiative corrections to $\tb$ discussed above, the scalar threshold in Nelson--Barr models also generates CP-violating dipole operators.  We follow the EFT treatment of Ref.~\cite{Alves:2025owr}, Sec.~VII C, and adapt it to the up-type PAx vector-like quark. The representative topology is shown in~\cref{fig:direct_nEDM}. In the EFT language it is matched first onto dipole operators involving $\chi$. It is then matched onto the up-quark EDM after $\chi$ is integrated out.

At low energies we define the up-quark EDM and cEDM by
\begin{align}
\label{eq:PAx_low_energy_dipoles}
    \mathcal L_{\rm dipole}
    \supset
    -\frac{i}{2}d_u\,\bar u\sigma^{\mu\nu}\gamma^5u\,F_{\mu\nu}
    -\frac{i}{2}g_s\tilde d_u\,\bar u\sigma^{\mu\nu}T^A\gamma^5u\,G^A_{\mu\nu} \ .
\end{align}
The direct contribution used in the main-text estimate keeps only the electromagnetic up-quark EDM.  In terms of the SMEFT dipole coefficient,
\begin{align}
\label{eq:PAx_du_from_Cugamma}
    d_u^\chi
    =
    -2e\,\frac{v_1}{\sqrt2}\,
    \Im\!\left[C_{u\gamma}\right]_{11} \ ,
    \qquad
    C_{u\gamma}
    =
    \frac{C_{uB}}{g'}
    +2I_3^u\frac{C_{uW}}{g} \ .
\end{align}
Since the CP-breaking scalar is a gauge singlet, the scalar-threshold dipole generates $C_{uB}$ and $C_{uG}$ but not $C_{uW}$, so $C_{u\gamma}=C_{uB}/g'$ for the contribution considered here.

The dictionary from the down-type notation of Ref.~\cite{Alves:2025owr} to PAx is
\begin{align}
    B\rightarrow \chi,\qquad
    d_R\rightarrow u_R,\qquad
    H\rightarrow H_1,\qquad
    Y^d\rightarrow Y^u,\qquad
    Y^B\rightarrow Y^\chi,\qquad
    M^B\rightarrow M_\chi \ .
\end{align}
The electric charge factor in the hypercharge dipole changes from $-1/3$ to $+2/3$.  After the Nelson--Barr right-handed rotation to the VLQ mass basis,
\begin{align}
\label{eq:PAx_mass_basis_dipole_couplings}
    w^\dagger
    =
    M_\chi^{-1}\mathcal M^{\chi u} \ ,
    \qquad
    Y^\chi
    =
    \textbf{Y}_u w \ ,
    \qquad
    F_i
    =
    \mathcal F_i\left(1-ww^\dagger\right)^{1/2} \ ,
    \qquad
    G_i
    =
    \mathcal F_iw \ ,
\end{align}
with $\mathcal M^{\chi u}=\textbf{B}^T$ and $M_\chi^2\simeq m_\chi^2+\textbf{B}^\dagger\textbf{B}$.  The CP-basis scalar Yukawa vectors are the same as in~\cref{app:PAxOneLoopMatching},
\begin{align}
    \mathcal{F}_1
    =
    \frac{\left(\textbf{Y}_{\chi}+\textbf{Y}_{\chi}'\right)^T}{\sqrt{2}} \ ,
    \qquad
    \mathcal{F}_2
    =
    \frac{i\left(\textbf{Y}_{\chi}-\textbf{Y}_{\chi}'\right)^T}{\sqrt{2}} \ .
\end{align}

Adapting Eq.~(75b) of Ref.~\cite{Alves:2025owr}, the effective PAx dipole coefficient is
\begin{align}
\label{eq:PAx_Cchiu_sigma_eff}
    16\pi^2\left[C_{\chi u}^{\sigma{\rm eff}}\right]_r
    =
    \frac12\left(M_S^{-2}\right)_{ik}
    \left[
        \left(\frac32\delta_{kj}+L_{kj}\right)
        \left(G_iM_\chi F_j\right)_r
        -
        \frac16
        \left(M_\chi G_i^\ast F_k\right)_r
    \right] \ ,
\end{align}
where $M_S^2$ is the real $\Phi_2$ scalar mass matrix, identified in the two-field truncation with the Hessian~\cref{eq:Phi2Hessian}, and $L_{ij}$ is the scalar-threshold logarithm matrix of Ref.~\cite{Alves:2025owr}.  The corresponding hypercharge and gluon dipoles are
\begin{align}
    C_{\chi u}^{\sigma B}
    =
    \frac23 g'\,C_{\chi u}^{\sigma{\rm eff}} \ ,
    \qquad
    C_{\chi u}^{\sigma G}
    =
    g_s\,C_{\chi u}^{\sigma{\rm eff}} \ .
\end{align}
Tree-level matching at the $\chi$ threshold then gives the direct up-quark EDM
\begin{align}
\label{eq:PAx_du_chi}
    d_u^\chi
    =
    \left(1.13\times10^{-3}\,\mathrm{e\,fm}\right)
    vv_1\,
    \Im\!\left[
        Y^\chi M_\chi^{-1}
        \left(\frac23\right)
        C_{\chi u}^{\sigma{\rm eff}}
    \right]_{11} \ ,
\end{align}
up to the overall sign convention of the dipole operator, which is immaterial for the EDM bound.  Here the factor $v$ in the prefactor is the reference electroweak vev used to write the numerical conversion in the same form as Ref.~\cite{Alves:2025owr}. For $v_1\simeq v$ this reduces to the direct up-type analogue of their Eq.~(157).

The parametric scaling follows immediately from~\cref{eq:PAx_Cchiu_sigma_eff}. For arbitrary $M_\chi$ and scalar threshold $M_S$, and in the absence of a large scalar-threshold logarithm,
\begin{align}
    C_{\chi u}^{\sigma{\rm eff}}
    \sim
    \frac{1}{16\pi^2}
    \frac{M_\chi}{M_S^2}\,F\,G \ ,
    \qquad
    d_u^\chi
    \sim
    \frac{e\,v_1}{16\pi^2M_S^2}
    \Im\!\left[(Y^\chi)_1F\,G\right] \ .
\end{align}
Using $Y^\chi=\textbf{Y}_u w$, $G=\mathcal Fw$, $w=\mathbf B^*/M_\chi$, and $m_u=y_u v_1/\sqrt2$, the first-generation contribution can be written parametrically as
\begin{align}
\label{eq:PAx_du_scaling}
    d_u^\chi
    \sim
    \frac{e}{16\pi^2}
    \frac{m_u}{M_S^2}
    y_\chi^2|w|^2
    \times\left(\text{order-one scalar and flavor factors}\right) \ .
\end{align}
For $M_S\sim v_\text{CP}$, the order-one-Yukawa regime gives $d_u^\chi\sim e m_u/(16\pi^2v_\text{CP}^2)$. In the fixed-threshold regime of~\cref{eq:PAx_Ychi_hierarchy}, with $|w|=\mathcal O(1)$, it instead receives the additional suppression $y_\chi^2\sim M_\chi^2/v_\text{CP}^2$. The observable constraint is imposed on the total neutron EDM in~\cref{eq:PAx_total_nEDM_main}.

The coefficient multiplying $\tb_{\rm eff}$ in that relation is a nonperturbative QCD input rather than a Nelson--Barr matching coefficient. We use the lattice-QCD result of Ref.~\cite{Dragos:2019oxn},
\begin{align*}
    d_n^{\tb}=-0.00152(71)\,\tb\,\mathrm{e\,fm} \ ,
\end{align*}
and round its central value to $0.0015\,\mathrm{e\,fm}$, following Ref.~\cite{Alves:2025owr}. The factor $-(0.20\pm0.02)$ is the up-quark EDM coefficient in the same low-energy hadronic relation~\cite{Gupta:2018lvp,Park:2025rxi,Bhattacharya:2015esa}. Both coefficients carry hadronic uncertainties, and the parameter scans use their central values. The cEDM and down- and strange-quark EDM terms in the general relation are not included in this estimate. In particular, down- and strange-quark EDMs would be relevant for down-type Nelson--Barr models. The omission of cEDMs is a restriction of the present estimate, rather than a statement that they vanish in the up-type model.

\subsection{Parameter scans of the neutron EDM}
\label{sec:PAx_nEDM_scans}

\begin{figure}[p]
    \centering
    \makebox[\textwidth][c]{\includegraphics[width=1.10\textwidth]{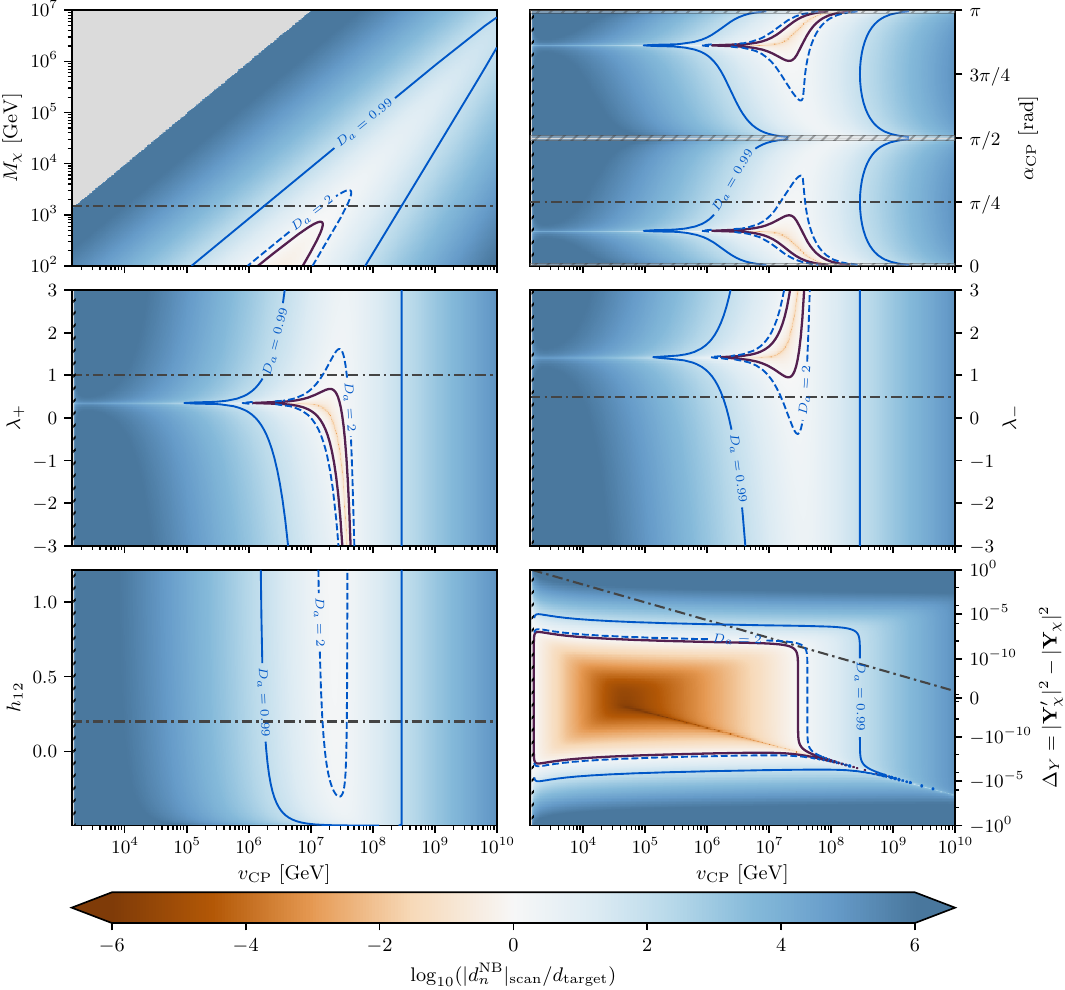}}
    \caption[Neutron-EDM parameter scans with loop-sized UV coefficient]{The six non-$C_{\rm UV}$ scans of~\cref{fig:NB_quality_axion_rescue} for $C_{\rm UV}=10^{-3}$, with the same benchmark, validity masks, and color scale. Blue solid curves mark $D_{a,\pi}^{\min}=0.99$ and dashed curves mark $D_{a,0}^{\max}=2$ at otherwise excluded points. Allowed masses lie toward $D_a=1$ from these boundaries. The entire valid $h_{12}$ slice exceeds the unrelaxed nEDM limit, so no plum equality contour appears there. Other colors, baseline curves, and hatching follow~\cref{fig:NB_quality_axion_rescue}.}
    \label{fig:NB_quality_axion_rescue_cuv_loop}
\end{figure}

\begin{figure}[p]
    \centering
    \makebox[\textwidth][c]{\includegraphics[width=1.10\textwidth]{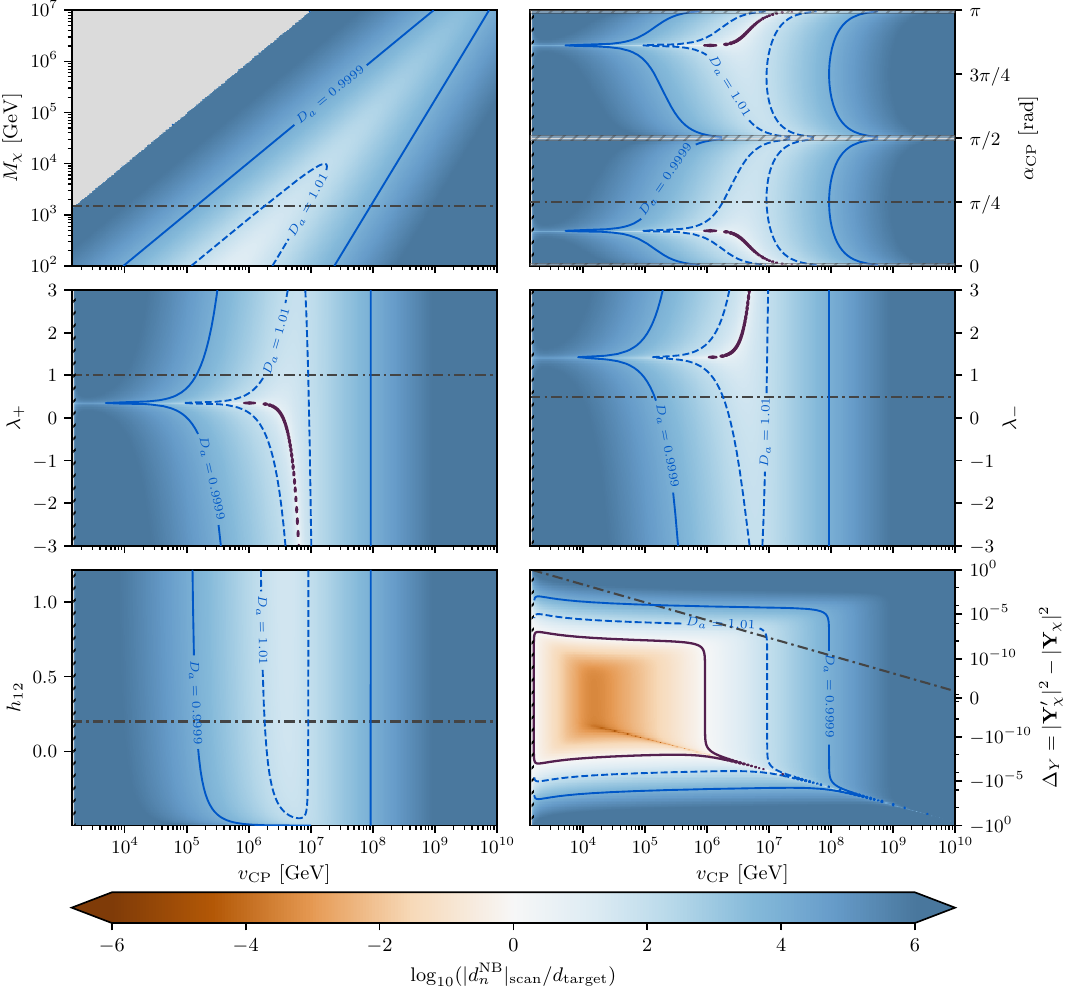}}
    \caption[Neutron-EDM parameter scans with unsuppressed UV coefficient]{As in~\cref{fig:NB_quality_axion_rescue_cuv_loop}, now with $C_{\rm UV}=1$. The blue solid and dashed rescue contours use $D_{a,\pi}^{\min}=0.9999$ and $D_{a,0}^{\max}=1.01$, respectively, to resolve the narrower allowed interval around the canonical value. Every valid point in the $M_\chi$ and $h_{12}$ slices exceeds the unrelaxed nEDM limit, so these panels have no plum equality contour.}
    \label{fig:NB_quality_axion_rescue_cuv_unsuppressed}
\end{figure}

This subsection specifies the benchmark, scan prescriptions, and validity conditions used for the neutron-EDM and axion-rescue contours in~\cref{fig:NB_quality_axion_rescue,fig:NB_quality_axion_rescue_cuv_loop,fig:NB_quality_axion_rescue_cuv_unsuppressed}.

The baseline inputs are given in~\cref{eq:PAx_moneyPlot_benchmark}.
We take $C_{\rm UV}=10^{-5}$ and use the conservative NB-only estimate in~\cref{eq:NB_nEDM_scan_estimate}, with the order-one direct-dipole normalization set to unity. Loop and UV terms retain their relative signs within $\Delta\tb$. Each panel varies its ordinate and $v_\text{CP}$, keeping other benchmark inputs fixed except as specified below. The UV estimate uses $m_\chi\simeq M_\chi$, an additional benchmark assumption as discussed after~\cref{eq:NBSCPDimOperators}.

The Yukawa-norm difference is $\Delta_Y\equiv|\mathbf Y'_\chi|^2-|\mathbf Y_\chi|^2$. Only its parametric size is set by $y_\chi\sim M_\chi/v_\text{CP}$ in the generic small-Yukawa regime without cancellations in $\mathbf B$: $|\Delta_Y|=\mathcal O((M_\chi/v_\text{CP})^2)$ or smaller. The plotted baseline chooses $\Delta_Y^{\rm bench}=(M_\chi/v_\text{CP})^2$, shown by the dash-dot curve. The $\Delta_Y$ panel instead replaces the difference directly in the loop term, leaving the UV and direct-dipole prescriptions unchanged. It is a sensitivity slice, since varying the underlying Yukawa vectors would generally change their mixing and dipole contributions as well. Values far from the baseline can require cancellations in $\mathbf B$ at fixed $M_\chi$. Equal norms give $\Delta_Y=0$ and cancel the retained leading-log contribution. Signed scans can exhibit cancellations, and narrow cancellation bands need not be fully resolved.

The phase scan fixes $(\lambda_4,\lambda_{344},\lambda_{44})=(0.9875,-0.125,0.13125)$, which reproduce the baseline Hessian at $\alpha_\text{CP}=\pi/4$. The quadratic combinations $\Lambda_v^2$ and $\tilde\mu_{34}^2$ follow~\cref{eq:alphaCPmin_alpha,eq:alphaCPmin_v} at each point, and the Hessian is recalculated using~\cref{eq:Phi2HessianEntries}. The $h_{12}$ scan varies $\lambda_4=h_{12}+6\lambda_{44}$ at $\alpha_\text{CP}=\pi/4$, keeping $\lambda_{344}$ and $\lambda_{44}$ fixed and retuning the quadratic combinations. Both scans impose~\cref{eq:lambda4_bound}. Other panels impose positivity of the specified Hessian. The exact CP-conserving phase rows are excluded from the CKM-generating branch, without claiming that all remaining points reproduce the measured CKM parameters.

Only $M_\chi<v_\text{CP}<\Lambda$ is plotted. The leading-log treatment is controlled for separated scalar and VLQ thresholds, as explained in~\cref{eq:NBLoopcontribution_appendix}. Points near comparable thresholds require finite matching and are only illustrative. The generic hierarchy suppresses the loop term as $(M_\chi/v_\text{CP})^2\log(v_\text{CP}/M_\chi)$ and is technically natural in the sense discussed in Ref.~\cite{Alves:2025owr}. For comparison, the unplotted coincident-threshold UV estimate with $C_{\rm UV}=1$ gives $v_\text{CP}\lesssim6\times10^8~\si{\giga\eV}$ at $\Lambda=\MPl$. This UV-only bound does not establish radiative safety.

To test the dependence on assumed UV suppression, \cref{fig:NB_quality_axion_rescue_cuv_loop,fig:NB_quality_axion_rescue_cuv_unsuppressed} repeat the six non-$C_{\rm UV}$ panels with $C_{\rm UV}=10^{-3}$ and $1$, respectively. The first is an illustrative loop-sized coefficient, with $1/(16\pi^2)\simeq6.3\times10^{-3}$, while the second represents an unsuppressed Wilson combination. The $C_{\rm UV}$ panel itself is already scanned in~\cref{fig:NB_quality_axion_rescue} and changes only in its baseline marker. All other inputs, masks, and color limits are held fixed. The increasingly broad blue regions show that stronger UV contributions worsen the NB-only nEDM estimate. For every $C_{\rm UV}$ shown, $D_a=1$ gives $\tb_{\rm eff}=0$ on the near-zero branch and rescues every point excluded by $\Delta\tb$ for which $0.2\lvert d_u^\chi\rvert<d_n^{\rm exp}$. The blue contours show how closely noncanonical masses must approach $D_a=1$ as the UV contribution grows.

\end{document}